\documentclass[
  aps,
  prd,
  reprint,
  amsmath,
  amssymb,
  superscriptaddress,
  floatfix,
  raggedbottom,
  nofootinbib,
  longbibliography
]{revtex4-2}

\usepackage[T1]{fontenc}
\usepackage{lmodern}
\usepackage{graphicx}
\usepackage{bm}
\usepackage{microtype}
\usepackage{xcolor}
\usepackage[
    colorlinks=true,
    linkcolor=blue,
    citecolor=blue,
    urlcolor=blue
]{hyperref}

\newcommand{\Omgw}{\Omega_{\mathrm{GW}}}
\newcommand{\Ompt}{\Omega_{\mathrm{PT}}}
\newcommand{\Ompeak}{\Omega_{\mathrm{peak}}}
\newcommand{\fpeak}{f_{\mathrm{peak}}}
\newcommand{\fsilk}{f_{\mathrm{silk}}}
\newcommand{\Tseg}{T_{\mathrm{seg}}}
\newcommand{\Nseg}{N_{\mathrm{seg}}}
\newcommand{\Dsilk}{\mathcal{D}_{\mathrm{silk}}}
\newcommand{\dd}{\mathrm{d}}
\newcommand{\ii}{\mathrm{i}}

\makeatletter
\def\@bibstyle{apsrev4-1}
\makeatother

\begin{document}

\title{Probing dissipative effects in cosmological phase transitions with space-based gravitational-wave detectors}

\author{Hansong Zhang}
\email{hansongphy@gmail.com}
\affiliation{International Centre for Theoretical Physics Asia-Pacific (ICTP-AP), University of Chinese Academy of Sciences (UCAS), Beijing, China}
\affiliation{Taiji Laboratory for Gravitational Wave Universe (Beijing/Hangzhou), University of Chinese Academy of Sciences, Beijing 100049, China}

\author{Qingyuan Liang}
\affiliation{Department of Statistics, The University of Auckland, Auckland, New Zealand}

\author{Sihao Xiao}
\affiliation{Institute of Theoretical Physics, Chinese Academy of Sciences, Beijing 100190, P. R. China}
\affiliation{School of Physical Sciences, University of Chinese Academy of Sciences, Beijing 100049, P. R. China}

\author{Yang Xiao}
\affiliation{School of Physics, Henan Normal University, Xinxiang 453007, P. R. China}

\author{Huai-Ke Guo}
\email{guohuaike@ucas.ac.cn}
\affiliation{International Centre for Theoretical Physics Asia-Pacific (ICTP-AP), University of Chinese Academy of Sciences (UCAS), Beijing, China}
\affiliation{Taiji Laboratory for Gravitational Wave Universe (Beijing/Hangzhou), University of Chinese Academy of Sciences, Beijing 100049, China}

\begin{abstract}
Gravitational waves from first-order phase transitions (PTs) in the early
Universe are natural targets for space-based gravitational-wave observatories.
Dissipative effects can suppress the high-frequency part of the standard
sound-wave spectrum. We introduce a dissipation scale $\fsilk$ to characterize
the strength of this effect. In this work, we investigate how dissipation
affects the detectability of PT signals with Taiji and under what conditions
the dissipative spectrum can be distinguished from the standard sound-wave
spectrum. We use simulated Taiji data incorporating realistic instrumental
noise, a Galactic double-white-dwarf (DWD) foreground, and an extragalactic
compact-binary background. In our Bayesian analysis, we find that strong
parameter degeneracies lead to complex posterior distributions and substantial
variations in the estimated Bayesian evidence across independent sampling runs.
We therefore use frequentist profile-likelihood tests calibrated with mock data.
We find that detecting a PT signal is particularly challenging when the peak
frequency of the standard PT spectrum lies near the DWD turnover, where
dissipation can further enhance the degeneracy between the two spectra and
increase the signal-to-noise ratio (SNR) required for detection. For a PT
peak frequency of $1.13\,\mathrm{mHz}$, the required SNR in ideal data rises from
about 27 in the weak-dissipation limit to about 147 when
$\fsilk=1.73\,\mathrm{mHz}$. For sufficiently strong PT signals, the two PT
spectra are generally easier to distinguish at intermediate values of
$\fsilk$. However, at certain values, the dissipative spectrum closely resembles
a standard PT spectrum with a lower amplitude and shifted peak, producing sharp
drops in detection probability. These results demonstrate Taiji's potential to
detect dissipative features in gravitational-wave spectra from PTs. Accounting
for these effects is important for detecting PT signals and may help us better
understand the underlying new physics.
\end{abstract}

\maketitle

\section{Introduction}
\label{sec:introduction}

Since the first direct detection of gravitational waves from GW150914 in 2015,
gravitational-wave physics has entered a new era~\cite{LIGOScientific:2016aoc}.
In addition to individually detectable signals, gravitational waves from many
weaker, unresolved sources can contribute to a gravitational-wave background
(GWB)~\cite{Romano:2016dpx}. Over the past decade, pulsar timing
arrays have found evidence for the GWB at nanohertz frequencies
\cite{NANOGrav:2023gor,EPTA:2023fyk,Xu:2023wog,Reardon:2023gzh}, while the
LIGO--Virgo--KAGRA (LVK) network has placed increasingly stringent upper limits
on the GWB at tens of hertz~\cite{KAGRA:2013rdx,Virgo:2025aai}. Space-based
missions Taiji, LISA, and TianQin are expected to open a new window for GWB
detection in the millihertz band
\cite{Ruan:2018tsw,LISA:2017pwj,TianQin:2015yph,Gong:2021gvw}.

The GWB may contain astrophysical contributions from compact binaries as well
as cosmological contributions from new physics in the early
Universe~\cite{Caprini:2018mtu}. It can therefore encode information about the
evolution of galactic structure and shed light on physics beyond the reach of
terrestrial accelerators~\cite{Cai:2017cbj,Bian:2025ifp,Romero:2021kby}. For
Taiji, LISA, and TianQin, the foreground from unresolved Galactic double white
dwarfs (DWDs) can dominate the observed background in parts of this band and
overlap with a cosmological contribution, making the two components difficult
to distinguish~\cite{Romano:2016dpx,Boileau:2022ter,Liu:2023qap}.

A first-order phase transition (PT) is one possible source of the cosmological
GWB
\cite{Witten:1984rs,Hogan:1986dsh,Cai:2017cbj,Mazumdar:2018dfl,Athron:2023xlk,Hindmarsh:2020hop}. As the Universe cools, bubbles of the new phase
nucleate and expand. Their expanding walls transfer part of the released energy
to the surrounding plasma, generating pressure and velocity perturbations that
propagate as sound waves. These waves continue to source gravitational radiation
after the bubbles collide~\cite{Hindmarsh:2013xza,Hindmarsh:2015qta}. The
resulting gravitational-wave spectrum is often approximated by a broken power
law~\cite{Hindmarsh:2017gnf}. For suitable transition parameters, its peak can
lie in the millihertz band, making it a potential target for space-based
detectors~\cite{Caprini:2015zlo,Caprini:2019egz,Huang:2025uer}. However,
dissipation can modify this standard spectrum. Viscosity and thermal diffusion
damp the sound waves, causing shorter-wavelength disturbances to decay more
rapidly. This preferentially suppresses the high-frequency part of the
gravitational-wave spectrum~\cite{Guo:2023koq,Guo:2026ofc}. Similar effects have
also been studied in detail in the context of scalar-induced gravitational
waves~\cite{Yu:2024xmz,Yu:2025cqu,Domenech:2025bvr}. In this work, we describe
the high-frequency suppression with a phenomenological factor characterized by
the frequency $\fsilk$.

Previous studies have investigated the detectability of PT signals in simulated
LISA~\cite{Caprini:2024hue,Hindmarsh:2024ttn} and
Taiji~\cite{Huang:2025uer,Liang:2026nvn} data in the presence of a Galactic DWD
foreground. In this paper, we use simulated Taiji data to study how dissipation
changes the signal strength required to detect a PT contribution and when
the resulting spectrum can be distinguished from the standard sound-wave
prediction.

To avoid degeneracies among the underlying phase-transition parameters, we model
the standard sound-wave spectrum as a broken power law characterized by its peak
amplitude $\Ompeak$ and peak frequency $\fpeak$. We obtain the dissipative
spectrum by multiplying the standard spectrum by a suppression factor with
characteristic frequency $\fsilk$. We then perform both Bayesian and frequentist
analyses. In the Bayesian analysis, we find that parameter degeneracies produce a
complex posterior geometry that is difficult to explore reliably, and independent
runs yield unstable estimates of the Bayesian evidence. We therefore use
frequentist hypothesis tests based on profile-likelihood statistics for our
sensitivity forecasts, without requiring a full reconstruction of the posterior
distribution.

In our frequentist analysis, we use large sets of mock data to calibrate the
null distributions of the two test statistics and set thresholds corresponding
to a 5\% false-alarm rate. We then determine the signal-to-noise ratio (SNR)
required for a blind search for PT signals, with or without dissipation, to
cross the detection threshold and examine how $\fsilk$ affects the detectability
and distinguishability of the two PT spectra. When the PT peak frequency
$\fpeak$ lies near the DWD turnover, a stronger signal is generally needed to
identify a PT contribution. In this region, dissipation can shift the PT peak
closer to the DWD turnover and steepen its high-frequency tail, further
increasing the SNR required for detection. At the same time, the
spectral change can help distinguish dissipative PT from standard PT, provided
enough signal power remains. This reveals an interesting competition between
identifying a PT signal in the presence of instrumental noise and astrophysical
foregrounds and distinguishing dissipative from standard PT spectra. We also
examine how these competing effects shape the probability of detecting
dissipation as $\fsilk$ varies.

Section~\ref{sec:theory} introduces the gravitational-wave spectrum from sound
waves and its dissipative correction. Section~\ref{sec:data} specifies the mock-data settings,
likelihood, and parameter ranges. Section~\ref{sec:statistics} presents the
statistical analyses and sensitivity forecasts. We summarize the physical
implications in Sec.~\ref{sec:discussion}.
\section{Gravitational waves from sound waves and dissipative suppression}
\label{sec:theory}

A cosmological PT proceeds through the nucleation,
growth, and merger of bubbles of the stable phase
\cite{Linde:1981zj,Turner:1992tz}. As the bubble walls expand, they transfer
part of the released energy to the surrounding plasma
\cite{Ignatius:1993qn,Kamionkowski:1993fg}, setting the fluid in motion and
generating sound waves. These waves can continue to propagate and source
gravitational waves long after the bubbles collide. Numerical
fluid simulations have established this sound-wave stage as an important and
often dominant source of the GWB from a PT
\cite{Hindmarsh:2013xza,Hindmarsh:2015qta}. The spectrum retains information
about the characteristic bubble separation, the kinetic energy deposited in
the fluid, and the duration for which the sound-wave source remains coherent
\cite{Hindmarsh:2016lnk,Jinno:2020eqg}.

\subsection{Standard sound-wave spectrum}
\label{sec:standard-spectrum}

We describe the GWB by its dimensionless
fractional gravitational-wave energy density per logarithmic frequency interval,
\begin{equation}
\Omega_{\rm GW}(f)
\equiv
\frac{1}{\rho_{\rm c}}
\frac{\dd\rho_{\rm GW}}{\dd\ln f},
\qquad
\rho_{\rm c}=\frac{3H_0^2}{8\pi G}.
\label{eq:omega-definition}
\end{equation}
Here $\rho_{\rm c}$ is the present-day critical energy density and $H_0$ is the
present-day Hubble expansion rate. The standard sound-wave spectrum can be
described phenomenologically as
\cite{Caprini:2015zlo,Caprini:2019egz,Hindmarsh:2017gnf}:
\begin{align}
h^2\Omega_{\rm sw}(f)
={}&2.65\times10^{-6}
\left(\frac{H_*}{\beta}\right)
\left(\frac{\kappa_{\rm sw}\alpha}{1+\alpha}\right)^2
\notag\\
&\quad\times
\left(\frac{100}{g_*}\right)^{1/3}
v_w\,\Upsilon\,S_{\rm sw}\!\left(\frac{f}{f_{\rm sw}}\right),
\label{eq:physical-sw-spectrum}
\\
S_{\rm sw}(x)
={}&x^3
\left(\frac{7}{4+3x^2}\right)^{7/2},
\qquad
x=\frac{f}{f_{\rm sw}},
\label{eq:sw-shape}
\\
f_{\rm sw}
={}&1.9\times10^{-5}\ {\rm Hz}\,
\frac{\beta/H_*}{v_w}
\notag\\
&\quad\times
\left(\frac{T_*}{100\ {\rm GeV}}\right)
\left(\frac{g_*}{100}\right)^{1/6}.
\label{eq:sw-peak-frequency}
\end{align}
Here \(h \equiv H_0 / (100\,\mathrm{km\,s^{-1}\,Mpc^{-1}})\) is the
dimensionless Hubble parameter. The spectrum amplitude depends on the transition
strength \(\alpha\) and on the efficiency \(\kappa_{\rm sw}\) with which the
released vacuum energy is converted into bulk fluid motion
\cite{Espinosa:2010hh,Giese:2020rtr}. The factor \(\Upsilon\) accounts for the
finite lifetime of the sound-wave source
\cite{Guo:2020grp,Ellis:2020awk,RoperPol:2023dzg}.

The peak frequency \(f_{\rm sw}\) reflects the characteristic scale of the
transition, which depends on the bubble-wall velocity \(v_w\) and the inverse
duration \(\beta\). We express the latter in units of the Hubble rate \(H_*\) at
the transition as \(\beta/H_*\). The peak frequency also depends on the
transition temperature \(T_*\) and the effective number \(g_*\) of relativistic
degrees of freedom in the plasma.
The sound-wave spectrum has also been studied using more detailed hydrodynamic
models~\cite{Cai:2023guc,Tian:2024ysd,Caprini:2024gyk} and simulations in
an expanding universe~\cite{Wang:2026jnh,Zou:2026hnb}.

\subsection{Dissipation of the sound-wave source}
\label{sec:damping}

Viscosity and thermal diffusion gradually dissipate energy in the sound waves
generated by a PT. In linear hydrodynamics, the attenuation rate grows with the
square of the sound-wave number, so shorter-wavelength modes decay more
rapidly~\cite{Guo:2023koq}. Since the stress sourcing gravitational waves is
quadratic in the fluid velocity, each gravitational-wave mode receives
contributions from pairs of sound modes~\cite{Hindmarsh:2019phv,Guo:2023koq}.
Their attenuation suppresses the resulting gravitational-wave spectrum.

To model this effect, we approximate the attenuation of different sound-mode
pairs by a single effective scale \(k_{\rm silk}\). The gravitational-wave
production rate at wave number \(k\) is then reduced by
\begin{equation}
\exp\!\left[-\left(\frac{k}{k_{\rm silk}}\right)^2
\frac{\tau}{\Delta\eta_{\rm sw}}\right],
\label{eq:effective-source-attenuation}
\end{equation}
where \(\tau\) is the elapsed conformal time and \(\Delta\eta_{\rm sw}\) is the
sound-wave lifetime. Assuming that the production rate without dissipation is
approximately constant over this interval, we average over the source lifetime.
The corresponding present-day frequencies are \(f=k/(2\pi a_0)\) and
\(\fsilk=k_{\rm silk}/(2\pi a_0)\), where \(a_0\) is the scale factor today.
The resulting phenomenological dissipation factor is
\begin{equation}
\Dsilk(f;\fsilk)
=
\frac{1-\exp[-(f/\fsilk)^2]}{(f/\fsilk)^2}.
\label{eq:damping-factor}
\end{equation}
The value of \(\fsilk\) depends on the strength of dissipation and the lifetime
of the sound waves. Stronger dissipation or a longer lifetime shifts \(\fsilk\)
to lower frequencies. Dissipation is typically weak for an electroweak-scale PT,
but it can be stronger in a weakly coupled dark sector, where the dissipative
turnover can lie in the millihertz band~\cite{Guo:2026ofc}. We therefore treat
\(\fsilk\) as a free effective spectral parameter.
A detailed derivation of this one-scale factor and its underlying approximations
is given in Appendix~\ref{app:viscous-damping}.

For \(f\ll\fsilk\), the factor approaches unity and the spectrum is nearly
unaffected. At \(f=\fsilk\), it has decreased to \(1-e^{-1}\simeq0.632\).
For \(f\gg\fsilk\), it scales as \((\fsilk/f)^2\), giving the dissipative
spectrum two additional inverse powers of \(f\) relative to the standard
spectrum~\cite{Guo:2026ofc}.

\subsection{Effective spectrum}
\label{sec:effective-spectrum}

\begin{figure*}[!tbp]
  \centering
  \includegraphics[width=0.98\textwidth]{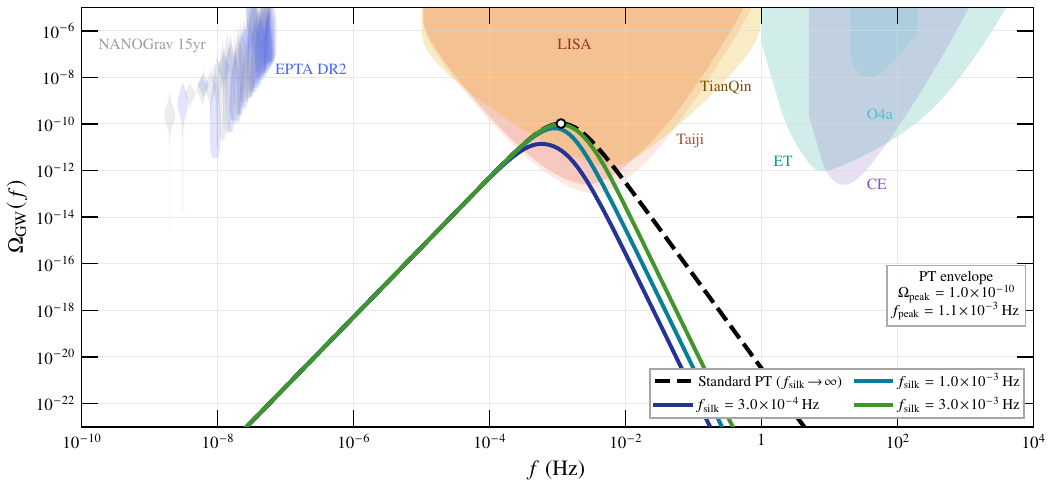}
  \caption{Comparison between standard and dissipatively suppressed
  PT spectra. All curves share the same underlying peak amplitude
  \(\Ompeak\) and frequency \(\fpeak\), differing only in the dissipative scale
  \(\fsilk\). The standard curve represents the non-dissipative limit
  \(\fsilk\rightarrow\infty\). The shaded regions show the NANOGrav 15-year
  \cite{NANOGrav:2023gor} and EPTA DR2new (10.3-year) \cite{EPTA:2023fyk}
  free-spectrum densities, the LVK O1--O4a \(2\sigma\) power-law-integrated
  sensitivity \cite{Virgo:2025aai}, and the projected power-law-integrated
  sensitivities for LISA, Taiji, TianQin, ET, and CE
  \cite{Smith:2019wny,Ruan:2018tsw,TianQin:2015yph,Hild:2010id,LIGOScientific:2016wof,Thrane:2013oya},
  with four years of effective observation and a threshold SNR of 10.}
  \label{fig:pt-family}
\end{figure*}

To avoid degeneracies among the underlying physical parameters of the
phenomenological sound-wave model, we describe the standard spectrum with an
effective broken power law characterized by its peak amplitude \(\Ompeak\) and
peak frequency \(\fpeak\)~\cite{Gowling:2021gcy,Gowling:2022pzb}. The standard
and dissipative spectra are then given by
\begin{align}
\Ompt^{\rm std}(f)
&=\Ompeak\,
S_{\rm sw}\!\left(\frac{f}{\fpeak}\right),
\label{eq:effective-standard}
\\
\Ompt^{\rm diss}(f)
&=\Ompt^{\rm std}(f)\,
\Dsilk(f;\fsilk).
\label{eq:effective-damped}
\end{align}
For finite \(\fsilk\), dissipation lowers the peak amplitude and shifts the peak
to a lower frequency. The standard spectrum is recovered in the limit
\(\fsilk\rightarrow\infty\).
Figure~\ref{fig:pt-family} compares the standard PT spectrum with dissipative
spectra for different values of \(\fsilk\).

\section{Taiji mock data and likelihood}
\label{sec:data}

In this work, we simulate Taiji mock data in the frequency domain, assuming an
equal-arm configuration and neglecting the Sagnac effect. We include test-mass
acceleration noise and optical metrology system (OMS) noise, assuming the same
power spectral density for each noise type across all links. The GWB includes
the unresolved Galactic DWD foreground, an additional astrophysical background
modeled as a power law, and a cosmological PT background. We assume all
components to be stationary and Gaussian, while the GWB components are also
assumed to be isotropic.

\subsection{Frequency grid and A/E/T response}
\label{sec:aet-response}

We assume a stationary, equal-arm Taiji constellation with arm length
\(L=3.0\times10^9\,\mathrm{m}\), neglecting the breathing of the arms. The
effective observing time is taken to be
\(125\,829\,120\,\mathrm{s}\) (approximately \(3.99\) yr), divided into
\(\Nseg=96\) independent segments of duration
\(\Tseg=1\,310\,720\,\mathrm{s}\). For each segment, the positive Fourier
frequencies are
\begin{equation}
f_k=\frac{k+1}{\Tseg},
\qquad
k=0,\ldots,131071.
\label{eq:frequency-grid}
\end{equation}
We restrict the analysis to \(3\times10^{-5}\)--\(0.1\,\mathrm{Hz}\),
retaining \(131033\) bins (\(k=39,\ldots,131071\)) with the original
frequency spacing \(1/\Tseg\).

We assume that laser frequency noise has been sufficiently suppressed by
time-delay interferometry (TDI), and construct the orthogonal \(A\), \(E\), and
\(T\) channels from the Michelson \(X\), \(Y\), and \(Z\) channels
\cite{Prince:2002hp}. We express the signal response and instrumental-noise
power spectral densities (PSDs) in the \(\delta L/L\) convention, where
\(\delta L\) is the optical-path-length difference between the two arms
\cite{Guan:2025idx}. For an isotropic GWB, the corresponding response functions
are~\cite{Smith:2019wny}
\begin{align}
R_A(f)=R_E(f)
&=\frac{9}{5}\,
\frac{|W|^2}{1+(3x/4)^2},
\label{eq:response-ae}
\\
R_T(f)
&=\frac{x^6|W|^2}
{1008\,[1+(5/16128)x^8]},
\label{eq:response-t}
\end{align}
where
\begin{equation}
x=\frac{2\pi fL}{c},
\qquad
|W|^2=4\sin^2x,
\label{eq:x-w}
\end{equation}
with \(|W|^2\) the TDI transfer factor.
For \(x\ll1\), the gravitational-wave response of the T channel is strongly
suppressed, making it an approximate null channel.

For a GWB with fractional energy density \(\Omgw(f)\),
the equivalent one-sided strain spectral density before the TDI response is
\begin{equation}
S_h(f)
=
\frac{3H_0^2}{4\pi^2f^3}\Omgw(f).
\label{eq:omega-to-psd}
\end{equation}
Applying the channel response \(R_a(f)\) to \(S_h(f)\) and adding the
instrumental noise PSD \(N_a(f;\bm\theta_n)\) gives the total model PSD in
channel \(a\in\{A,E,T\}\):
\begin{equation}
P_a(f;\bm\theta)
=
N_a(f;\bm\theta_n)
+
R_a(f)S_h(f;\bm\theta_{\rm signal}).
\label{eq:channel-total-psd}
\end{equation}
The vectors \(\bm\theta_{\rm signal}\) and \(\bm\theta_n\) denote the signal and noise
parameter vectors, respectively.

\subsection{Instrument noise}
\label{sec:instrument-noise}

The one-sided PSDs of the OMS displacement noise and test-mass acceleration
noise are parameterized as follows~\cite{Chen:2023zkb}:
\begin{align}
P_{\rm oms}(f)
&=(\delta x)^2
\left[1+\left(\frac{2\times10^{-3}\,\mathrm{Hz}}{f}\right)^4\right],
\label{eq:oms-noise}
\\
P_{\rm acc}(f)
&=(\delta a)^2
\left[1+\left(\frac{4\times10^{-4}\,\mathrm{Hz}}{f}\right)^2\right]
\notag\\
&\quad\times
\left[1+\left(\frac{f}{8\times10^{-3}\,\mathrm{Hz}}\right)^4\right].
\label{eq:acc-noise}
\end{align}
For Taiji, the nominal displacement amplitude is
\(\delta x=8\times10^{-12}\,\mathrm{m\,Hz}^{-1/2}\) and the acceleration
amplitude is \(\delta a=3\times10^{-15}\,\mathrm{m\,s}^{-2}\mathrm{Hz}^{-1/2}\)
\cite{Ruan:2018tsw,Chen:2023zkb}.

Propagating these noise sources through the TDI combinations yields the
intermediate noise functions
\begin{align}
N_1={}&\frac{4|W|^2}{L^2}
\left[
P_{\rm oms}
+\frac{2P_{\rm acc}}{(2\pi f)^4}(1+\cos^2x)
\right],
\label{eq:n1}
\\
N_2={}&-\frac{2|W|^2}{L^2}
\left[
P_{\rm oms}
+\frac{4P_{\rm acc}}{(2\pi f)^4}
\right]\cos x.
\label{eq:n2}
\end{align}
The channel noise PSDs are \(N_A=N_E=N_1-N_2\) and \(N_T=N_1+2N_2\).
For numerical stability at low frequencies, we evaluate the latter in the
equivalent form
\begin{equation}
N_T
=
\frac{4|W|^2}{L^2}
\left[
P_{\rm oms}(1-\cos x)
+
\frac{2P_{\rm acc}}{(2\pi f)^4}(1-\cos x)^2
\right].
\label{eq:positive-t-noise}
\end{equation}

\subsection{GWB components}
\label{sec:stochastic-components}

The total gravitational-wave energy density entering
Eq.~\eqref{eq:omega-to-psd} is the sum of three physical contributions
\cite{Liang:2025zku,Liang:2026wwz}:
\begin{equation}
\Omgw(f)
=
\Ompt(f)
+\Omega_{\rm DWD}(f)
+\Omega_{\rm ast}(f).
\label{eq:omega-total}
\end{equation}
The cosmological PT component \(\Ompt(f)\) is evaluated using
either the standard sound-wave spectrum [Eq.~\eqref{eq:effective-standard}] or
the dissipative spectrum [Eq.~\eqref{eq:effective-damped}].

\begin{figure*}[!tbp]
  \centering
  \includegraphics[width=0.98\textwidth]{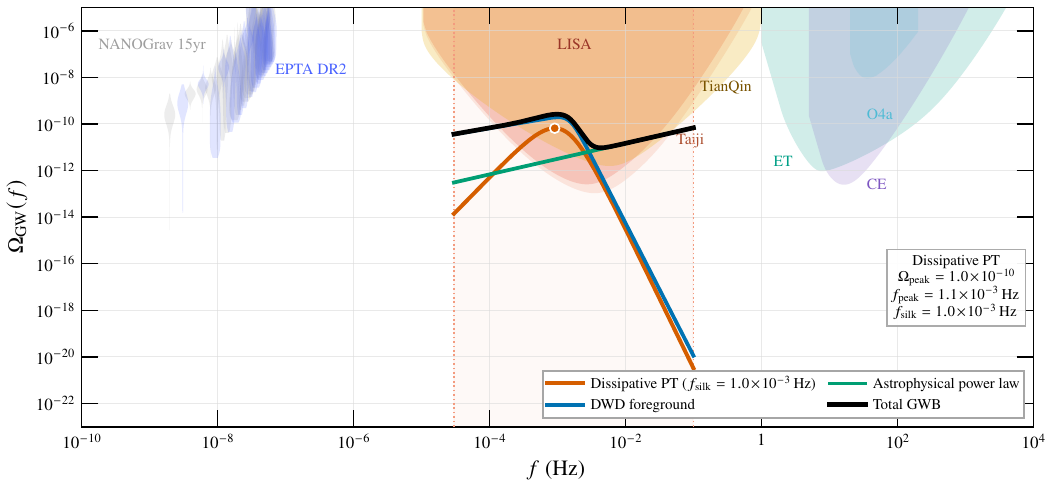}
  \caption{Spectral components of the GWB for a representative dissipative
  injection with \(\fsilk=10^{-3}\,\mathrm{Hz}\). The total energy density
  \(\Omgw\) includes the dissipatively suppressed PT signal, the
  unresolved Galactic DWD foreground, and the astrophysical power-law background.
  The shaded PTA free-spectrum densities and the LVK, LISA, Taiji, TianQin, ET, and CE
  sensitivity regions are identical to those in Fig.~\ref{fig:pt-family}.}
  \label{fig:injected-components}
\end{figure*}

The unresolved Galactic DWD foreground is modeled by a broken power law,
\begin{equation}
\Omega_{\rm DWD}(f)
=
\frac{A_1(f/f_*)^{\alpha_1}}
{1+A_2(f/f_*)^{\alpha_2}},
\qquad
f_*=\frac{c}{2\pi L},
\label{eq:dwd}
\end{equation}
adopting the parameterization of Ref.~\cite{Chen:2023zkb}. Here \(A_1\) controls
the overall normalization, while \(A_2\), \(\alpha_1\), and \(\alpha_2\)
determine the turnover and spectral slopes. The extra astrophysical background
from unresolved extragalactic sources is parameterized as a power law,
\begin{equation}
\Omega_{\rm ast}(f)
=
\Omega_{\rm ast,ref}
\left(\frac{f}{10^{-3}\,\mathrm{Hz}}\right)^{\epsilon}.
\label{eq:astro-power-law}
\end{equation}
Here \(\Omega_{\rm ast,ref}\) is the amplitude at \(1\,\mathrm{mHz}\), and
\(\epsilon\) is the spectral index. A spectral index \(\epsilon=2/3\)
corresponds to the energy density produced by
circular compact-binary inspirals \cite{Chen:2018rzo}.
Figure~\ref{fig:injected-components} shows these three components and their sum
for a representative dissipative PT injection.

\subsection{Mock Fourier data}
\label{sec:mock-data}

Given the total channel PSD \(P_a(f_k;\bm\theta)\), we generate mock data from
the Gaussian model.

For each TDI channel \(a\in\{A,E,T\}\), segment \(s\), and frequency bin \(k\),
the Fourier coefficient of the Gaussian process can be written as
\begin{equation}
d_{ask}
=
\sqrt{\frac{\Tseg P_a(f_k)}{4}}
\left(\xi^{(1)}_{ask}+\ii\xi^{(2)}_{ask}\right),
\label{eq:mock-fourier}
\end{equation}
where \(\xi^{(1)}_{ask}\) and \(\xi^{(2)}_{ask}\) are independent draws from
\(\mathcal N(0,1)\). The resulting Fourier coefficients satisfy
\(\mathbb E|d_{ask}|^2=\Tseg P_a(f_k)/2\).

Table~\ref{tab:detector-settings} summarizes the detector configuration used to
generate the mock data.

\begin{table}[t]
\caption{Taiji mock-data configuration.}
\label{tab:detector-settings}
\begin{ruledtabular}
\begin{tabular}{lc}
Quantity & Value \\
\hline
Arm length \(L\) & \(3.00\times10^9\,\mathrm{m}\) \\
Channels & A, E, T \\
Segment duration \(\Tseg\) & \(1\,310\,720\,\mathrm{s}\) \\
Number of segments \(\Nseg\) & 96 \\
Total duration & \(125\,829\,120\,\mathrm{s}\) \\
Analysis frequency band & \([3\times10^{-5},0.10]\,\mathrm{Hz}\) \\
\end{tabular}
\end{ruledtabular}
\end{table}

\begin{table*}[t]
\caption{Priors, search ranges, and reference injection values used in the
analysis. The logarithms of \(\delta a\) and \(\delta x\) use values in
\(\mathrm{m\,s^{-2}\,Hz^{-1/2}}\) and \(\mathrm{m\,Hz^{-1/2}}\), respectively.
In Fig.~\ref{fig:bayesian-prior-sensitivity}, we additionally use
the narrower prior
$\fpeak/\mathrm{Hz}\sim\mathrm{LogUniform}[2.82\times10^{-4},10^{-2}]$
to examine how the prior range affects parameter recovery.
For the frequentist analysis, the injected noise and astrophysical-component
parameters have the same reference values as in
Figs.~\ref{fig:bayesian-prior-sensitivity} and~\ref{fig:bayesian-repeatability}.
We scan a grid of PT parameters to study how they affect detection sensitivity.}
\label{tab:parameters}
\renewcommand{\arraystretch}{1.12}
\begin{ruledtabular}
\begin{tabular}{lcccc}
Parameter & Prior & Search range
& \shortstack{Reference\\(Fig.~\ref{fig:bayesian-prior-sensitivity})}
& \shortstack{Reference\\(Fig.~\ref{fig:bayesian-repeatability})} \\
\hline
\(\log_{10}\delta a\) & \(\mathrm{Uniform}[-16.50,-13.00]\) & \([-16.50,-13.00]\) & \(-14.52\) & \(-14.52\) \\
\(\log_{10}\delta x\) & \(\mathrm{Uniform}[-13.00,-10.00]\) & \([-13.00,-10.00]\) & \(-11.10\) & \(-11.10\) \\
\(\log_{10}A_1\) & \(\mathrm{Uniform}[-18.00,-5.00]\) & \([-18.00,-5.00]\) & \(-15.40\) & \(-15.40\) \\
\(\alpha_1\) & \(\mathrm{Uniform}[-15.00,-3.00]\) & \([-15.00,-3.00]\) & \(-5.70\) & \(-5.70\) \\
\(\log_{10}A_2\) & \(\mathrm{Uniform}[-10.00,5.00]\) & \([-10.00,5.00]\) & \(-6.32\) & \(-6.32\) \\
\(\alpha_2\) & \(\mathrm{Uniform}[-10.00,-1.00]\) & \([-10.00,-1.00]\) & \(-6.20\) & \(-6.20\) \\
\(\log_{10}\Omega_{\rm ast,ref}\) & \(\mathrm{Uniform}[-15.00,-8.00]\) & \([-15.00,-8.00]\) & \(-11.50\) & \(-11.50\) \\
\(\epsilon\) & \(\mathrm{Uniform}[0.00,1.00]\) & \([0.00,1.00]\) & \(0.67\) & \(0.67\) \\
\(\Ompeak\) & \(\mathrm{LogUniform}[10^{-15},10^{-5}]\) & \([0,10^{-5}]\) & \(8.65\times10^{-10}\) & \(1.04\times10^{-10}\) \\
\(\fpeak\) (Hz) & \(\mathrm{LogUniform}[10^{-7},7.94\times10^{-1}]\) & \([7.63\times10^{-7},10^{-1}]\) & \(3.16\times10^{-4}\) & \(1.13\times10^{-3}\) \\
\(\fsilk\) (Hz) & \(\mathrm{LogUniform}[10^{-6},1]\) & \([7.63\times10^{-7},1]\) & \(1.29\times10^{-4}\) & \(1.00\times10^{-3}\) \\
\end{tabular}
\end{ruledtabular}
\end{table*}

\subsection{Segment-summed likelihood}
\label{sec:likelihood}

In our stationary, equal-arm model with an isotropic GWB, the \(A\), \(E\), and
\(T\) channels are uncorrelated, which greatly simplifies the likelihood.
We treat the data segments as independent and use the Whittle approximation to
neglect correlations between frequency bins \cite{Whittle:1953,Goodman:1963}.
For each channel and frequency,
the \(\Nseg\) Fourier coefficients enter the likelihood through the
segment-summed periodogram
\begin{equation}
Q_{ak}=\sum_s|d_{ask}|^2,
\label{eq:summed-periodogram}
\end{equation}
which follows a Gamma distribution (shape--scale parameterization),
\begin{equation}
Q_{ak}
\sim
\operatorname{Gamma}\left(
\Nseg,\frac{\Tseg P_a(f_k;\bm\theta)}{2}
\right).
\label{eq:gamma-distribution}
\end{equation}
Omitting additive constants independent of \(\bm\theta\)
yields the log likelihood used in the numerical analysis:
\begin{align}
\ln\mathcal L(\bm\theta)
={}&-\sum_{a,k}
\Bigg[
\Nseg\ln\left(
\frac{\Tseg P_a(f_k;\bm\theta)}{2}
\right)
\notag\\
&\qquad
+
\frac{2Q_{ak}}{\Tseg P_a(f_k;\bm\theta)}
\Bigg].
\label{eq:gamma-log-likelihood}
\end{align}
The sum over \(k\) includes only the frequency bins in the analysis band.
The segment-summed likelihood has the same parameter dependence as the
segment-level complex-Gaussian likelihood and reduces the computational cost.

\subsection{Analysis parameters}
\label{sec:parameter-table}

\begin{figure*}[!t]
  \centering
  \includegraphics[width=\textwidth]{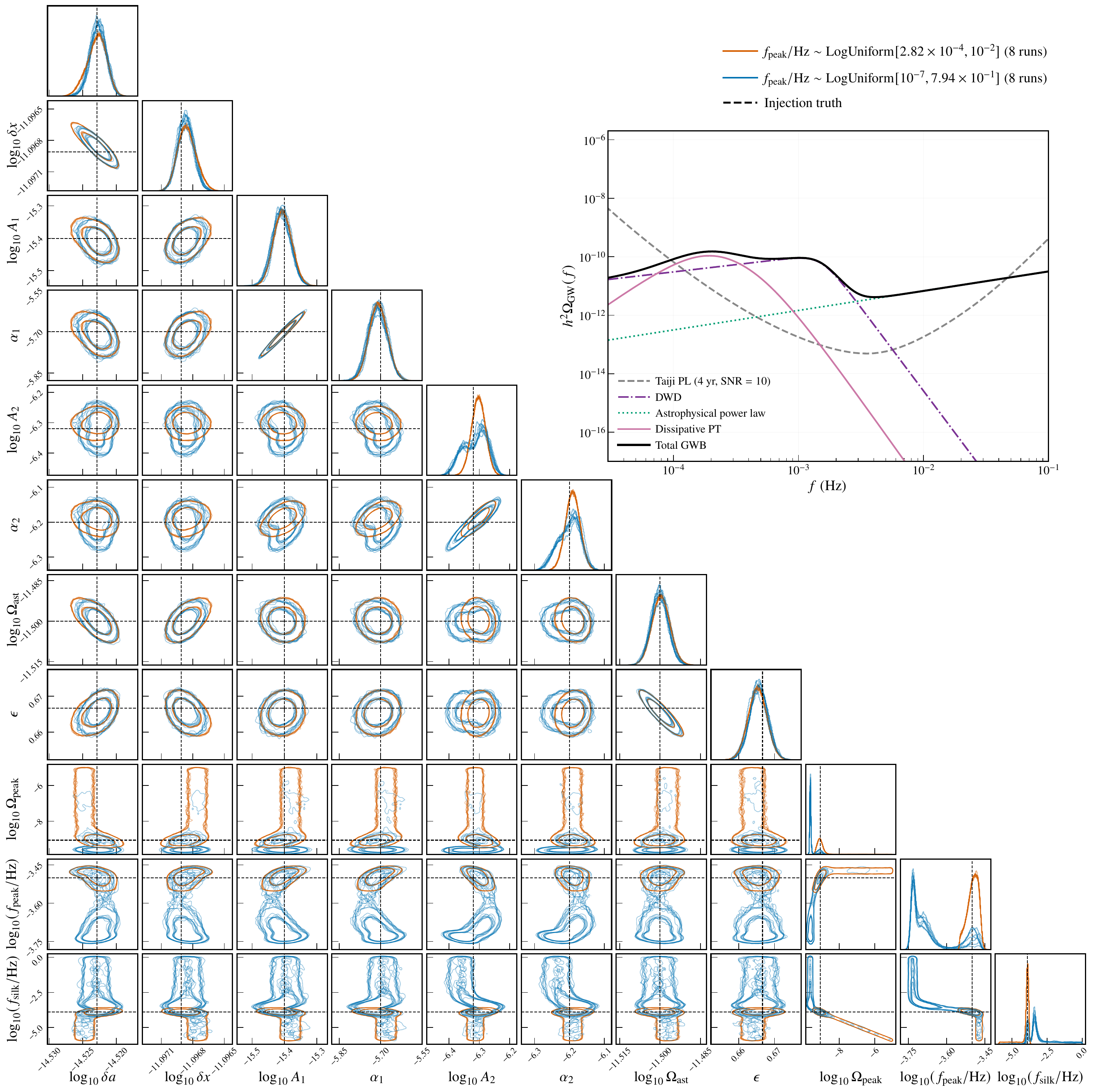}
  \caption{Sensitivity of dissipative-PT parameter recovery to the
  peak-frequency prior. Orange contours use
  $\fpeak/\mathrm{Hz}\sim\mathrm{LogUniform}[2.82\times10^{-4},10^{-2}]$, while blue
  contours use $\mathrm{LogUniform}[10^{-7},7.94\times10^{-1}]$. For each prior,
  contours from eight independent sampler runs on the same mock data are
  overlaid, with identical priors for the remaining parameters. Black dashed lines mark the
  injected values. The inset shows the injected dissipative PT, DWD, and
  astrophysical power-law spectra, their total contribution, and the Taiji power-law-integrated
  sensitivity for four years of observation and a threshold SNR of 10.
  The broader prior admits competing solutions away from the injected
  parameters, where changes in the PT spectrum are compensated by changes in
  the noise and astrophysical components, producing a similar total PSD.}
  \label{fig:bayesian-prior-sensitivity}
\end{figure*}

\begin{figure*}[!t]
  \centering
  \includegraphics[width=\textwidth]{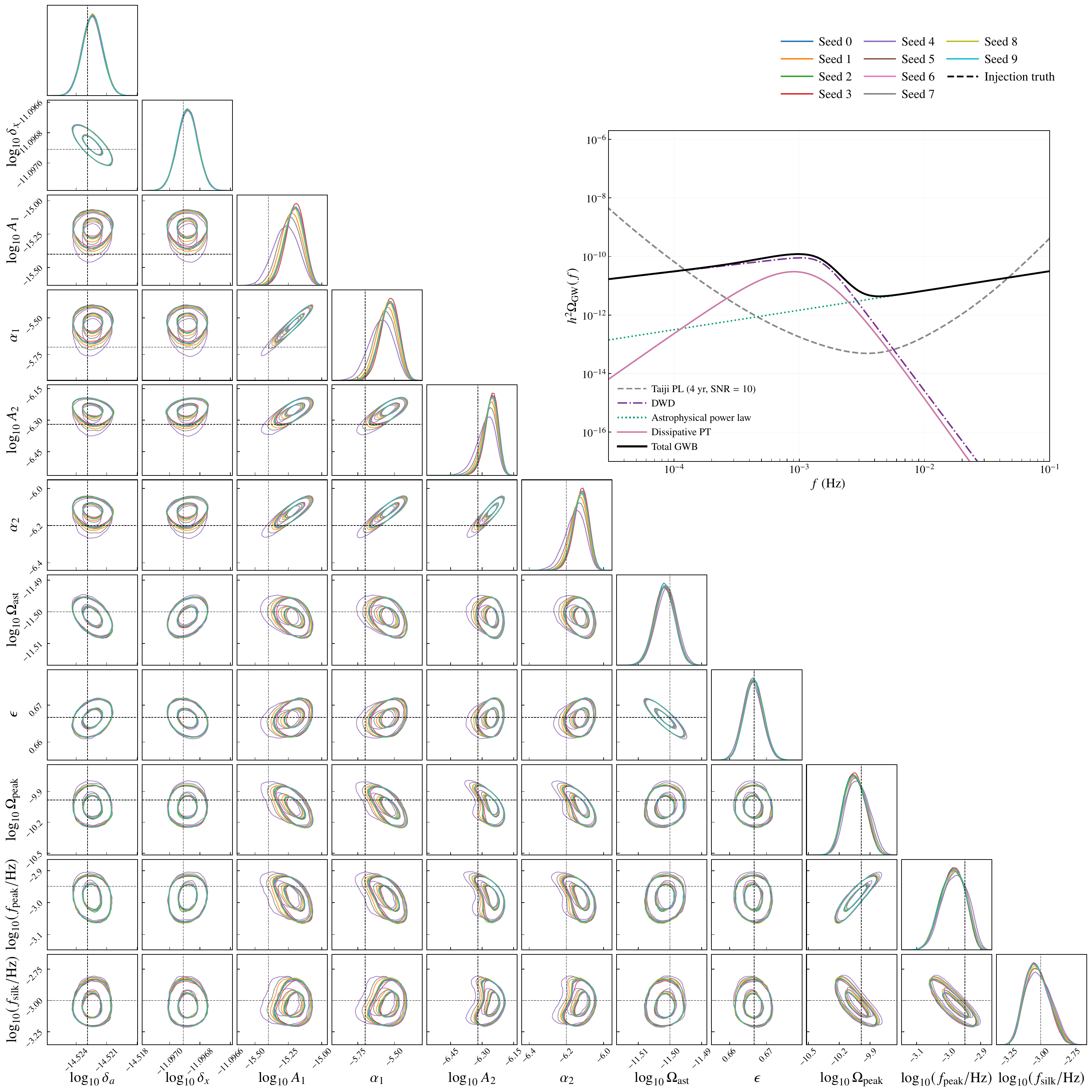}
  \caption{Run-to-run variation in the recovery of a dissipative PT injection.
  Colors show ten independent sampler seeds applied to the same mock data
  and priors. Black dashed lines mark the injected values. The inset shows
  the injected dissipative PT, DWD, and astrophysical power-law spectra,
  their total contribution, and the Taiji power-law-integrated sensitivity
  for four years of observation and a threshold SNR of 10.}
  \label{fig:bayesian-repeatability}
\end{figure*}

Table~\ref{tab:parameters} summarizes the Bayesian priors, the parameter ranges
used in the frequentist searches, and the reference injections used in
Figs.~\ref{fig:bayesian-prior-sensitivity} and~\ref{fig:bayesian-repeatability}.
The search ranges for \(\fpeak\) and \(\fsilk\) extend beyond the analysis
band because a spectrum can contribute power within the band even when its
characteristic frequencies lie outside it.

\section{Statistical analysis}
\label{sec:statistics}

To assess Taiji's sensitivity to dissipative effects in a PT signal, we
employ both Bayesian and frequentist methods. We first examine how the
prior range affects parameter recovery and attempt to compare the models using
Bayes factors. Unfortunately, we find that the evidence estimates are unstable
across independent sampling runs~\cite{Higson:2018parametererrors,Higson:2018cqj},
preventing a reliable estimation of the Bayes factors. We therefore turn to
frequentist hypothesis tests using mock-calibrated profile-likelihood statistics
to assess the detectability of PT signals and determine when the dissipative
spectrum can be distinguished from the standard sound-wave spectrum.

\subsection{Bayesian inference}
\label{sec:bayesian}

\subsubsection{Posterior inference and prior dependence}

Given data $d$ and a model hypothesis $M$, the posterior probability density is
\begin{equation}
\begin{aligned}
p(\bm\theta\mid d,M)
&=\frac{\mathcal L(d\mid\bm\theta,M)\,\pi(\bm\theta\mid M)}{Z_M},
\\
Z_M
&=\int \mathcal L(d\mid\bm\theta,M)\,
\pi(\bm\theta\mid M)\,\dd\bm\theta,
\end{aligned}
\label{eq:bayesian-posterior-evidence}
\end{equation}
where $\pi(\bm\theta\mid M)$ is the prior density and $Z_M$ is the Bayesian
evidence. We assign the independent priors listed in Table~\ref{tab:parameters}.
We sample the posterior and estimate the evidence using nested sampling
implemented in BlackJAX~\cite{Cabezas:2024BlackJAX,Yallup:2026wnr}.

\begin{figure*}[!t]
  \centering
  \includegraphics[width=\textwidth]{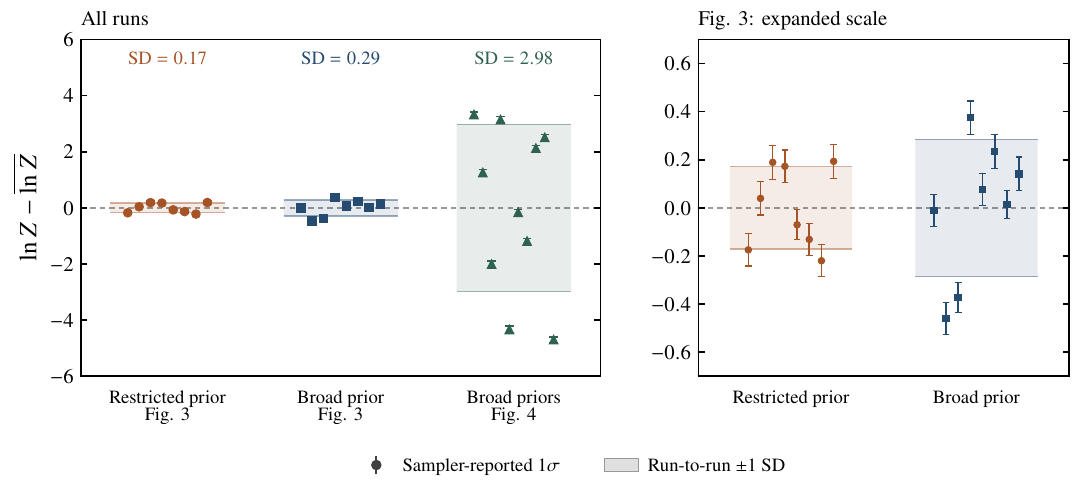}
  \caption{Repeatability of the evidence estimates for the injections in
  Figs.~\ref{fig:bayesian-prior-sensitivity} and~\ref{fig:bayesian-repeatability}.
  Copper and navy points show the eight runs with restricted and broad
  peak-frequency priors in Fig.~\ref{fig:bayesian-prior-sensitivity}; forest-green
  points show the ten runs in Fig.~\ref{fig:bayesian-repeatability}.
  Each group is centered on its own mean $\ln Z$. Error bars give the
  $1\sigma$ uncertainties reported by the sampler, while shaded bands show
  the observed run-to-run $\pm1$ standard deviation. The right panel enlarges
  the two groups from Fig.~\ref{fig:bayesian-prior-sensitivity}.}
  \label{fig:bayesian-evidence-comparison}
\end{figure*}

The peak frequency $\fpeak$ sets the location of the underlying standard PT
spectrum relative to Taiji's sensitivity and the DWD foreground. Its value can
therefore affect both the strength of the signal in the sensitive band and the
degree of spectral overlap with the foreground. Since $\fpeak$ is not known in
advance, we consider a broad prior covering the Taiji analysis band and
extending beyond it. To examine how the prior range affects parameter recovery,
we first use
$\fpeak/\mathrm{Hz}\sim\mathrm{LogUniform}[2.82\times10^{-4},10^{-2}]$
and then broaden it to $\mathrm{LogUniform}[10^{-7},7.94\times10^{-1}]$, keeping
the other priors unchanged. We perform eight independent sampler runs with
20,000 live points for each prior on the same mock data.

Figure~\ref{fig:bayesian-prior-sensitivity} shows the resulting posteriors.
With the restricted prior, the main posterior peaks remain near the injected
values and agree well across runs. The posteriors also show a strong degeneracy
between $\Ompeak$ and $\fsilk$ at small $\fsilk$. In this regime, the
dissipation factor approaches $(\fsilk/f)^2$ in the sensitive band
[Eq.~\eqref{eq:damping-factor}]. At fixed $\fpeak$, the PT spectrum then
depends on $\Ompeak$ and $\fsilk$ through the combination $\Ompeak\fsilk^2$,
so that a smaller $\fsilk$ can be compensated by a larger $\Ompeak$.

With the broader prior, the posterior for $\fpeak$ becomes multimodal, with a
second, more prominent peak at $\fpeak\simeq0.185\,\mathrm{mHz}$, below the
lower bound of the restricted prior. This competing solution favors a smaller
$\Ompeak$ and a larger $\fsilk$, corresponding to weaker dissipation. Changes
in the PT spectrum are compensated by adjustments to the other components,
leaving the total PSD close to that of the injected model. The choice of prior
on $\fpeak$ therefore affects not only the recovery of the peak frequency
itself but also the inferred strength of dissipation.

\subsubsection{Repeatability of posterior and evidence estimates}

Bayesian evidence is commonly used to compare competing models through Bayes
factors. However, we find that the evidence estimates are unstable across
independent sampling runs. This instability is associated with a complex
posterior geometry arising from degeneracies between the DWD foreground and the
PT spectrum.

To illustrate this, we consider a second dissipative injection, whose parameters
are listed in Table~\ref{tab:parameters}. Its peak frequency,
$\fpeak=1.13\,\mathrm{mHz}$, lies close to the DWD turnover near
$1\,\mathrm{mHz}$. We perform ten independent sampler runs with 10,000 live
points using the same mock data and priors.
Figure~\ref{fig:bayesian-repeatability} shows that the
main PT posterior peaks lie in similar regions and the instrumental-noise
marginals nearly coincide, but the DWD posterior distributions differ
appreciably between runs in both their centers and widths.

Figure~\ref{fig:bayesian-evidence-comparison} shows the corresponding evidence
estimates. For the injection in Fig.~\ref{fig:bayesian-repeatability},
the sample standard deviation of $\ln Z$ is $2.98$, about 28 times the
mean uncertainty of $0.105$ reported by the sampler. For the injection in
Fig.~\ref{fig:bayesian-prior-sensitivity}, the corresponding standard
deviations are $0.17$ and $0.29$ for the restricted and broad priors,
respectively. These fluctuations are smaller, but still exceed the mean
uncertainties reported by the sampler by factors of $2.5$ and $4.3$,
respectively.

This instability makes reliable Bayesian model comparison difficult. We
therefore turn to frequentist profile-likelihood statistics, which require
reliable likelihood maximization but not evidence calculations.
\subsection{Frequentist profile-likelihood analysis}
\label{sec:frequentist}

The frequentist analysis is based on profile-likelihood ratios. For each model
hypothesis $M$, the maximized log likelihood is
\begin{equation}
\hat\ell_M(d)
=
\max_{\bm\theta\in\mathcal S_M}
\ln\mathcal L_M(d\mid\bm\theta),
\label{eq:profile-maximum}
\end{equation}
where $\mathcal S_M$ is the parameter domain searched under that hypothesis,
with bounds listed in Table~\ref{tab:parameters}.

\subsubsection{Probing the presence of a PT-family component}

\paragraph{Test statistics and null distributions.}

We first compare the no-PT hypothesis
\begin{equation}
\begin{aligned}
\mathcal H_0&=\text{instrument noise}+\text{DWD}\\
&\quad+\text{astrophysical power law}
\end{aligned}
\label{eq:hypothesis-h0}
\end{equation}
with two alternatives,
\begin{equation}
\begin{aligned}
\mathcal H_{\rm std}&=\mathcal H_0+\text{standard PT},
\\
\mathcal H_{\rm diss}&=\mathcal H_0+\text{dissipative PT}.
\end{aligned}
\label{eq:hypotheses-pt}
\end{equation}
For each mock realization $d$, $\hat\ell_0(d)$, $\hat\ell_{\rm std}(d)$,
and $\hat\ell_{\rm diss}(d)$ are the log likelihoods maximized over all
parameters of the no-PT, standard-PT, and dissipative-PT hypotheses,
respectively. We suppress $d$ below for brevity. To quantify how much each PT
hypothesis can improve the fit relative to $\mathcal H_0$, we define
\begin{align}
q_{\rm std}
&=2\left[\max(\hat\ell_0,\hat\ell_{\rm std})-\hat\ell_0\right],
\label{eq:q-std}
\\
q_{\rm diss}
&=2\left[\max(\hat\ell_0,\hat\ell_{\rm diss})-\hat\ell_0\right].
\label{eq:q-damp}
\end{align}
Using $q_{\rm std}$ or $q_{\rm diss}$ alone requires specifying the type of
PT signal in advance. We therefore adopt
\begin{equation}
\begin{aligned}
q_{\rm any}
&=2\left[\max(\hat\ell_0,\hat\ell_{\rm std},\hat\ell_{\rm diss})
-\hat\ell_0\right]
\\
&=\max(q_{\rm std},q_{\rm diss})
\end{aligned}
\label{eq:q-any}
\end{equation}
as the statistic for a blind PT search allowing either standard or dissipative
spectra.

\begin{figure*}[!tbp]
  \centering
  \includegraphics[width=0.48\textwidth]{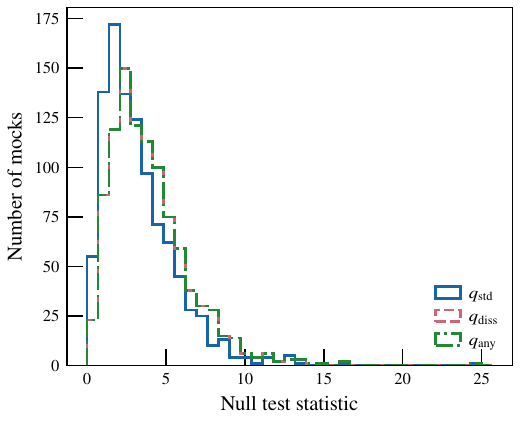}
  \hfill
  \includegraphics[width=0.48\textwidth]{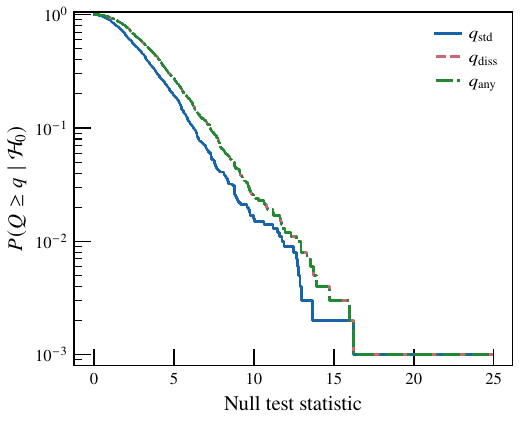}
  \caption{Left: three null distributions calibrated from 1000 independent
  mock realizations generated under the no-PT hypothesis. The blue, pink, and green curves show
  $q_{\rm std}$, $q_{\rm diss}$, and $q_{\rm any}$, respectively.
  The $q_{\rm diss}$ and $q_{\rm any}$ distributions have more probability in
  the high-$q$ tail than $q_{\rm std}$. Right: the corresponding probability
  that each statistic exceeds a given value $q$ under the no-PT hypothesis.}
  \label{fig:presence-null}
\end{figure*}

The conditions for Wilks' theorem~\cite{Wilks:1938dza,Davies:1977,SelfLiang:1987} are not satisfied in this
analysis. We therefore calibrate the null distributions using 1000 mock
datasets generated under the no-PT hypothesis, with the Taiji configuration in
Table~\ref{tab:detector-settings}. The injected noise amplitudes are $\delta
a=3.0\times10^{-15}\,\mathrm{m\,s^{-2}\,Hz^{-1/2}}$ and $\delta
x=8.0\times10^{-12}\,\mathrm{m\,Hz^{-1/2}}$. For the DWD foreground we set
$(\log_{10}A_1,\alpha_1,\log_{10}A_2,\alpha_2)=(-15.4,-5.7,-6.32,-6.2)$, while
the astrophysical power law has $\Omega_{\rm ast,ref}=10^{-11.5}$ at
$1\,\mathrm{mHz}$ and $\epsilon=2/3$.

Figure~\ref{fig:presence-null} shows their null distributions and the
corresponding probabilities of exceeding a given value. Qualitatively, the
distributions display a $\chi^2$-like shape: most values are small, with a
sparse upper tail. Even when no PT signal is injected, the additional PT
parameters can fit statistical fluctuations and give a higher likelihood
than the no-PT hypothesis. Positive values of $q$ therefore occur frequently
under $\mathcal H_0$.

For each statistic, we use the 95th percentile of its null distribution as
the detection threshold, corresponding to a 5\% false-alarm probability.
The empirical thresholds are
\begin{equation}
\begin{aligned}
q_{{\rm std},0.95}&=7.54,
\\
q_{{\rm diss},0.95}=q_{{\rm any},0.95}&=8.78.
\end{aligned}
\label{eq:presence-null95}
\end{equation}
The standard-PT distribution concentrates at smaller values, while the
dissipative and combined searches have similar, more populated upper tails.
The dissipative model has additional freedom through $\fsilk$ to fit statistical
fluctuations under the no-PT hypothesis. The threshold for $q_{\rm diss}$ is
therefore higher than that for $q_{\rm std}$ at the same false-alarm rate.
We account for this penalty by treating standard and dissipative
PT spectra as one combined signal family and applying its calibrated threshold,
$q_{{\rm any},0.95}=8.78$, to the sensitivity forecasts below.

\paragraph{Ideal-data statistics and signal-to-noise ratio.}
For a specified injection, the injected PSD determines the mean summed
periodograms. Evaluating $q$ on these means gives an ideal-data statistic
without generating a random realization \cite{Cowan:2010js}:
\begin{equation}
Q_{ak}^{\rm ideal}\equiv\left\langle Q_{ak}\right\rangle_{d\mid M,\bm\theta}
=\frac{\Nseg\Tseg}{2}P_a^{\rm true}(f_k).
\label{eq:presence-mean-data}
\end{equation}
Here, $M$ specifies the injected model, containing either standard or
dissipative PT together with instrumental noise and astrophysical components,
and $\bm\theta$ contains all its injection parameters. The brackets denote an
average over data realizations generated with this fixed model and parameter
set. The total injected channel PSD is $P_a^{\rm true}$.
With these mean periodograms held fixed, we maximize the likelihood under each
hypothesis to obtain $q_{\rm any}^{\rm ideal}$.

To express the signal strength required to cross the threshold in terms of
a familiar quantity, we introduce the signal-to-noise ratio (SNR).
Let $\bm\theta_0$ denote the parameters of the corresponding no-PT model,
with the noise and astrophysical-component parameters kept at their injection
values in $\bm\theta$.
For a data realization $d$, we define the fixed-parameter log-likelihood ratio
\begin{equation}
\Lambda(d;\bm\theta,\bm\theta_0)
=2\ln\frac{\mathcal L_M(d\mid\bm\theta)}
{\mathcal L_0(d\mid\bm\theta_0)}.
\label{eq:presence-fixed-lr}
\end{equation}
Different realizations give different values of $\Lambda$. We define the squared SNR by
averaging over data drawn from the injection model,
\begin{equation}
\rho^2(\bm\theta)
\equiv\left\langle
2\ln\frac{\mathcal L_M(d\mid\bm\theta)}
{\mathcal L_0(d\mid\bm\theta_0)}
\right\rangle_{d\mid M,\bm\theta}.
\label{eq:presence-kl}
\end{equation}
This expectation equals twice the Kullback--Leibler divergence \cite{Kullback:1951zyt} between the
data distributions specified by $(M,\bm\theta)$ and $(\mathcal H_0,\bm\theta_0)$,
which quantifies how much these two distributions differ.

For our likelihood, the average in Eq.~\eqref{eq:presence-kl} can be evaluated
using the mean periodograms in Eq.~\eqref{eq:presence-mean-data}, giving
\begin{equation}
\begin{aligned}
\rho^2&=2\Nseg\sum_{a,k}
\left[r_{ak}-\ln(1+r_{ak})\right],
\\
r_{ak}&=\frac{P_{{\rm PT},a}(f_k)}{P_{0,a}(f_k)},
\end{aligned}
\label{eq:presence-rho}
\end{equation}
where the PSDs are evaluated in the TDI channels. The PSD $P_{{\rm PT},a}$
contains only the PT-family contribution, while $P_{0,a}$ is the channel PSD
under the no-PT hypothesis, including instrumental noise, the DWD foreground,
and the astrophysical power-law component.

For $r_{ak}\ll1$, expanding the logarithm recovers the standard weak-signal SNR in these channels,
\begin{equation}
\begin{aligned}
\rho^2&\simeq\Nseg\sum_{a,k}r_{ak}^2
\\
&\simeq T_{\rm obs}\sum_a\int_{f_{\min}}^{f_{\max}}
\left[\frac{P_{{\rm PT},a}(f)}{P_{0,a}(f)}\right]^2\dd f,
\end{aligned}
\label{eq:presence-rho-weak}
\end{equation}
with $T_{\rm obs}=\Nseg\Tseg$. At large $r$, the exact term $2[r-\ln(1+r)]$
scales linearly with $r$. Retaining the full expression avoids overestimating
the likelihood separation by extrapolating the weak-signal approximation.

The SNR measures the strength of the PT contribution relative to
instrumental noise and astrophysical components at fixed parameter values.
In the detection test, however, the parameters of these components are allowed
to vary, and adjustments to them can mimic part of the PT contribution. A
signal with a large SNR can therefore remain difficult to identify when the
no-PT model provides a good fit to the total spectrum.

At fixed spectral shape, we vary the injected amplitude until
$q_{\rm any}^{\rm ideal}$ reaches the calibrated threshold. The SNR of this
injection defines the critical signal strength $\rho_{\rm crit}$ required to
meet the detection criterion.

\paragraph{Detection sensitivity to standard PT.}

\begin{figure}[!tbp]
  \centering
  \includegraphics[width=\columnwidth]{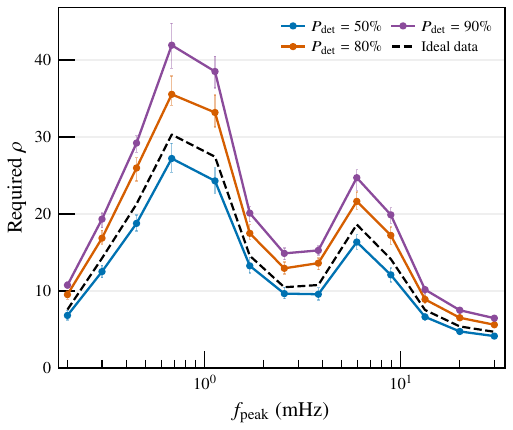}
  \caption{Detection sensitivity to standard PT using
  $q_{{\rm any},0.95}=8.78$. The black dashed line shows the SNR required to
  reach this threshold in ideal data. The blue, orange, and purple curves give
  the SNR required for 50\%, 80\%, and 90\% detection probability in fluctuating
  mock data, respectively. Error bars show 95\% confidence intervals
  on the required SNR due to the finite number of mock realizations
  \cite{Efron:1979bxm}.}
  \label{fig:presence-standard}
\end{figure}

In Fig.~\ref{fig:presence-standard}, the black dashed line shows the SNR
required for a standard PT signal to reach $q_{\rm any}^{\rm ideal}=8.78$
as its peak frequency varies. The other
curves show the SNR required for 50\%, 80\%, and 90\%
detection probability. At each peak frequency, we vary the injected standard-PT
amplitude and measure the fraction of mock realizations exceeding the threshold,
then locate the SNR corresponding to each detection probability.
The required signal strength
depends strongly on $\fpeak$, displaying two local maxima. The larger maximum,
around $0.7$--$1.1\,\mathrm{mHz}$, lies near the turnover of the injected DWD
spectrum at $1.03\,\mathrm{mHz}$. This is the region of severe PT--DWD
degeneracy in Bayesian parameter estimation. Distinguishing a PT contribution
from the DWD foreground here requires a stronger signal, producing the larger SNR maximum.

The second maximum, near $6\,\mathrm{mHz}$, lies farther from the DWD peak.
Here, fits under the no-PT hypothesis shift the astrophysical power-law
amplitude and slope to mimic part of the PT contribution, making the two
components harder to distinguish.

\paragraph{Detection sensitivity to dissipative PT.}
\label{sec:presence-dissipation-scale}

\begin{figure*}[!t]
  \centering
  \includegraphics[width=0.78\textwidth]{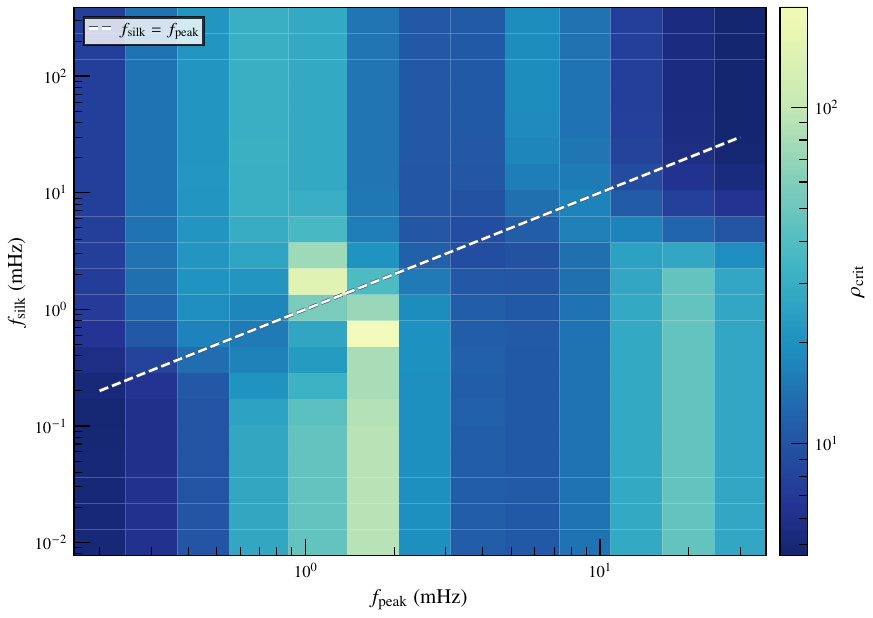}
  \caption{Critical SNR $\rho_{\rm crit}$ required for dissipative PT to reach
  $q_{{\rm any},0.95}=8.78$ in ideal data, shown by color on the
  $(\fpeak,\fsilk)$ grid. The white dashed line marks $\fsilk=\fpeak$.
  Near $\fpeak\sim1\,\mathrm{mHz}$, dissipation with $\fsilk\sim\fpeak$
  strengthens the confusion with the DWD foreground, increasing the SNR
  needed for detection.}
  \label{fig:presence-dissipative}
\end{figure*}

Figure~\ref{fig:presence-dissipative} shows the SNR required for a dissipative
PT signal to reach $q_{\rm any}^{\rm ideal}=8.78$. Dissipation shifts the peak
of the PT spectrum to lower frequencies and steepens its high-frequency tail.
As discussed in Sec.~\ref{sec:theory}, for $f\gg\fsilk$, the dissipation
factor approaches $\Dsilk\simeq(\fsilk/f)^2$, changing the high-frequency
dependence of the PT spectrum from $f^{-4}$ to $f^{-6}$.

For $\fpeak\sim1$--$2\,\mathrm{mHz}$, these changes can enhance the degeneracy
between the PT signal and the DWD foreground. For example, when
$\fpeak=1.13\,\mathrm{mHz}$, lowering $\fsilk$ to $1.73\,\mathrm{mHz}$ shifts
the peak of the PT spectrum to $1.02\,\mathrm{mHz}$, close to the DWD peak at
$1.03\,\mathrm{mHz}$. Their high-frequency tails also have similar slopes,
$f^{-6}$ for dissipative PT and $f^{\alpha_1}=f^{-5.7}$ for the injected DWD
foreground. The fitted DWD spectrum can therefore mimic more of the PT
contribution, increasing the required SNR from about 27 in the weak-dissipation
limit to about 147. As $\fsilk$ decreases further, the PT peak moves below the
DWD peak and the required SNR decreases again.

\subsubsection{Probing the dissipative component}

\begin{figure}[!tbp]
  \centering
  \includegraphics[width=\columnwidth]{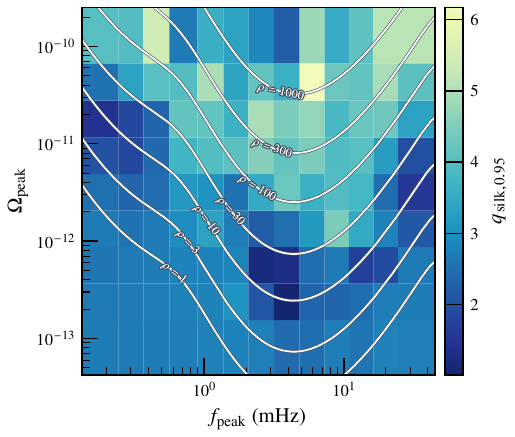}
  \caption{The 95\% null threshold $q_{{\rm silk},0.95}$ calibrated with
  standard-PT mocks on the injected $(\Ompeak,\fpeak)$ grid.
  Colors show the threshold. White contours show the standard-PT signal strength $\rho$
  defined in Eq.~\eqref{eq:presence-kl}.}
  \label{fig:qsilk-null-grid}
\end{figure}

\begin{figure*}[!tbp]
  \centering
  \includegraphics[width=0.96\textwidth]{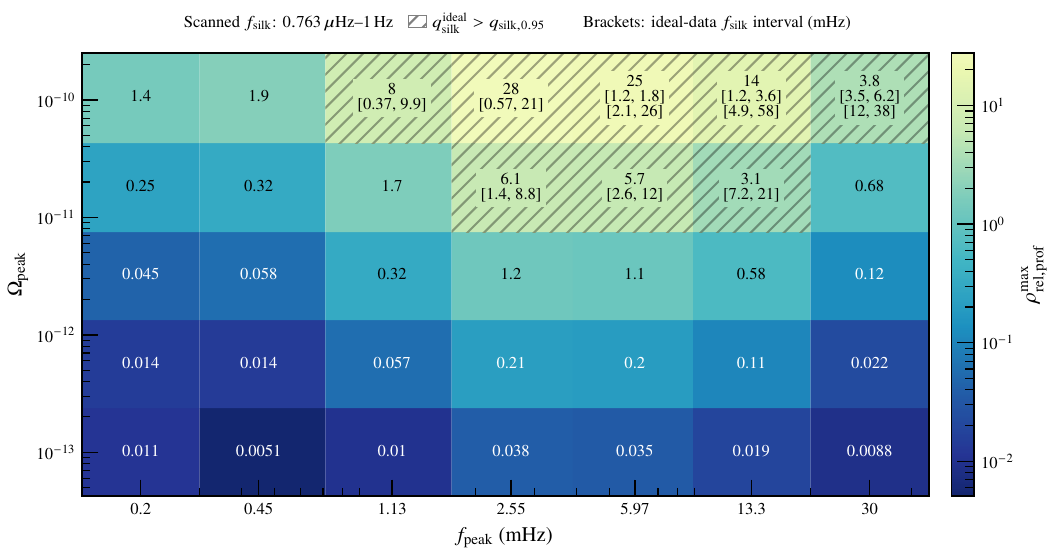}
  \caption{Distinguishability of dissipative PT from standard PT on a
  $7\times5$ subset of the $13\times9$ calibration grid in
  Fig.~\ref{fig:qsilk-null-grid}. At each grid point, we use the corresponding
  95\% null threshold $q_{{\rm silk},0.95}$ obtained in Fig.~\ref{fig:qsilk-null-grid}.
  Using ideal data with dissipative PT injections, we then scan $\fsilk$
  from $0.763\,\mu\mathrm{Hz}$ to $1\,\mathrm{Hz}$ to determine where
  $q_{\rm silk}^{\rm ideal}$ exceeds this threshold. Colors and cell labels
  show the maximum profiled
  relative SNR found in the scan. Hatching marks cells where the threshold
  can be exceeded; brackets give the corresponding $\fsilk$ intervals in mHz.
  The $\fsilk$ values giving these maxima in the hatched cells are marked by
  vertical dotted lines in Fig.~\ref{fig:dissipation-power}.
  }
  \label{fig:dissipative-envelope}
\end{figure*}

\begin{figure*}[!tp]
  \centering
  \includegraphics[width=0.75\textwidth]{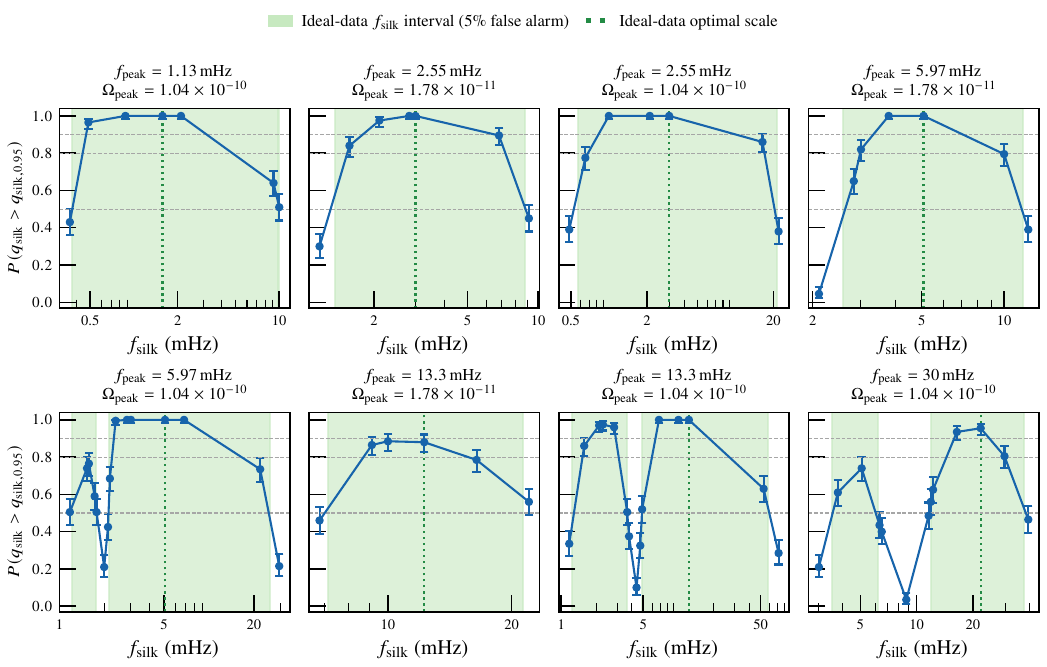}
  \caption{Detection probability of dissipative PT signals relative to the
  standard-PT null hypothesis for eight fixed amplitude--peak-frequency pairs.
  At each point, the detection probability is the fraction of 200 dissipative
  mock realizations for which $q_{\rm silk}>q_{{\rm silk},0.95}$.
  Error bars show 95\% confidence intervals
  on the detection probability due to the finite number of mock realizations
  \cite{Clopper:1934sws}.
  Shaded intervals mark the $\fsilk$ ranges exceeding the threshold in ideal
  data, and vertical dotted lines mark the corresponding optimal values of $\fsilk$.
  Horizontal lines indicate 50\%, 80\%, and 90\% detection probability.}
  \label{fig:dissipation-power}

  \vspace{2pt}

  \includegraphics[width=0.75\textwidth]{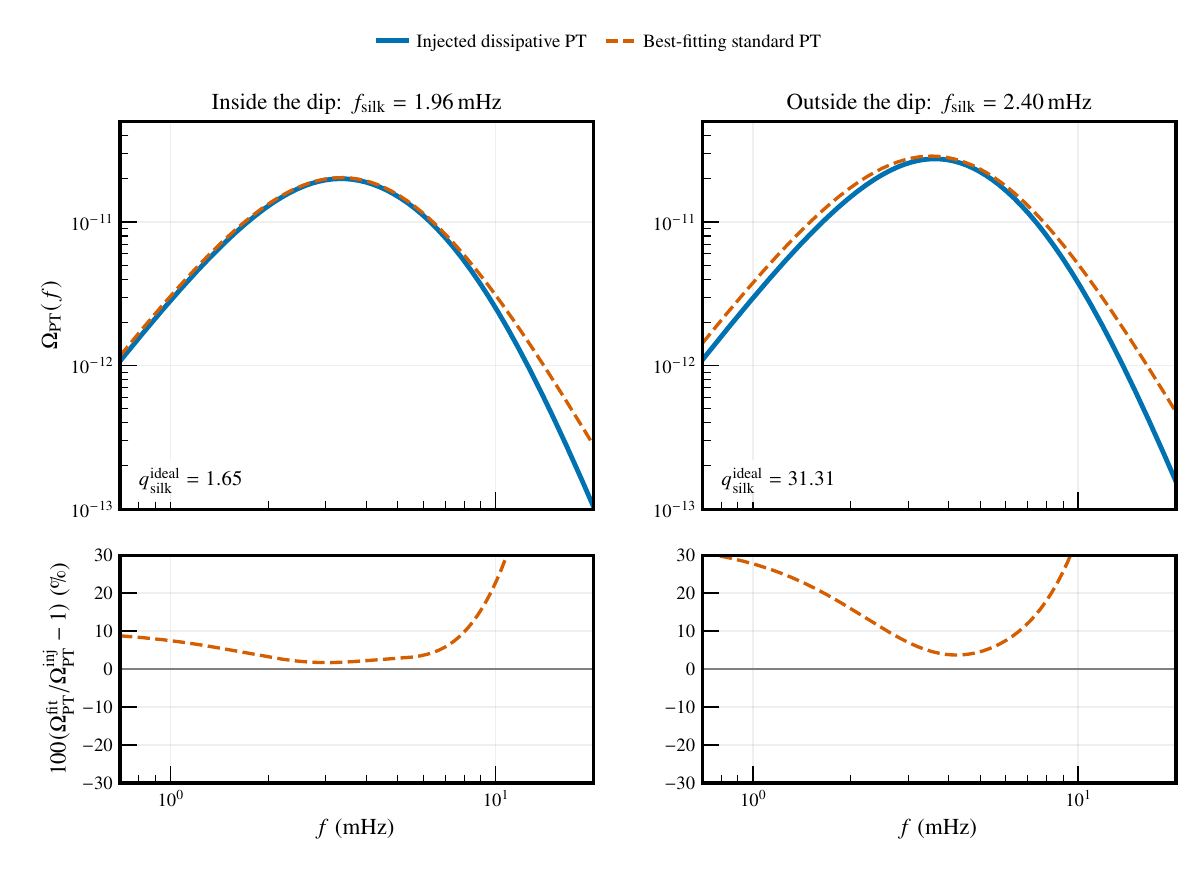}
  \caption{Spectral origin of a dip in the detection probability of dissipation.
  The two injections share $\Ompeak=1.04\times10^{-10}$ and
  $\fpeak=5.97\,\mathrm{mHz}$, with $\fsilk=1.96\,\mathrm{mHz}$ inside
  the dip (left) and $2.40\,\mathrm{mHz}$ outside it (right).
  The blue curves show the injected dissipative PT spectra; the orange dashed
  curves show the standard-PT components obtained by jointly fitting the PT,
  instrumental-noise, and astrophysical-component parameters.
  Near the dip, a standard-PT spectrum with a shifted peak and reduced amplitude
  closely reproduces the injected spectrum around its maximum. Away from the
  dip, differences remain on both sides of the peak. The lower panels show
  the fractional differences between the fitted and injected PT components.}
  \label{fig:silk-dip-spectra}
\end{figure*}

\paragraph{Test statistic and conditional null distributions.}
The first test asks whether a PT signal is present. We now ask whether its
spectrum can be distinguished from the standard sound-wave prediction.
The standard-PT model is the null hypothesis for this comparison. We define
the test statistic
\begin{equation}
\begin{aligned}
q_{\rm silk}
&=2\left[\max(\hat\ell_{\rm std},\hat\ell_{\rm diss})
-\hat\ell_{\rm std}\right]
\\
&=\max\left[0,2(\hat\ell_{\rm diss}-\hat\ell_{\rm std})\right].
\end{aligned}
\label{eq:q-silk}
\end{equation}

The null hypothesis now contains a PT signal whose amplitude and peak
frequency affect the distribution of $q_{\rm silk}$. We therefore calibrate
the null distribution on a two-dimensional grid of standard-PT injections in
$(\Ompeak,\fpeak)$. At each grid point, the injected noise and
astrophysical-component parameters are held at the values used in the preceding analysis, and
standard-PT mocks are fitted with both spectral models. We use 200 mock
realizations at 112 grid points and 500 at the remaining five. This gives a set of
null distributions in the $(\Ompeak,\fpeak)$ grid,
\begin{equation}
p\!\left(q_{\rm silk}\mid\bm\theta_{\rm std},\mathcal H_{\rm std}\right),
\label{eq:q-silk-conditional-null}
\end{equation}
where $\bm\theta_{\rm std}$ contains the standard-PT peak amplitude and frequency,
together with the noise and astrophysical component parameters used to
generate the mocks.
Its 95\% quantile, $q_{{\rm silk},0.95}(\bm\theta_{\rm std})$, sets the detection
threshold at a given $(\Ompeak,\fpeak)$. Figure~\ref{fig:qsilk-null-grid} shows
these thresholds across the grid; the white contours indicate the SNR of the
standard-PT injections.

\paragraph{Ideal-data statistics and relative signal-to-noise ratio.}
For a specified dissipative PT signal, we use the mean periodograms in
Eq.~\eqref{eq:presence-mean-data} to evaluate its distinguishability in ideal
data. We fit these mean periodograms with the standard and dissipative models
and insert the maximized log likelihoods into Eq.~\eqref{eq:q-silk}, obtaining
$q_{\rm silk}^{\rm ideal}$ for comparison with the calibrated threshold.

To quantify how closely a standard PT model can reproduce the dissipative
signal, we introduce a relative SNR. Let $\bm\theta_{\rm diss}$ specify the
dissipative injection, and let $\hat{\bm\theta}_{\rm std}$ denote the best-fitting
parameters under the standard-PT hypothesis for the mean periodograms. These
include the instrumental-noise and astrophysical-component parameters, which
are also varied in the fit. We define the profiled relative SNR by
\begin{equation}
\rho_{\rm rel,prof}^{2}
=2\left\langle
\ln\frac{\mathcal L_{\rm diss}(d\mid\bm\theta_{\rm diss})}
{\mathcal L_{\rm std}(d\mid\hat{\bm\theta}_{\rm std})}
\right\rangle_{d\mid \mathcal H_{\rm diss},\bm\theta_{\rm diss}}.
\label{eq:relative-snr-definition}
\end{equation}
The average is over data realizations generated under the dissipative-PT
hypothesis with fixed injection parameters $\bm\theta_{\rm diss}$.
This measures the remaining spectral difference from the best-fitting
standard PT, instrumental noise, and astrophysical components. For our Gamma likelihood, the mean periodograms
give the exact expression
\begin{equation}
\begin{aligned}
\rho_{\rm rel,prof}^{2}
&=2\Nseg\sum_{a,k}\left[R_{ak}-1-\ln R_{ak}\right],
\\
R_{ak}&=\frac{P_a^{\rm diss}(f_k;\bm\theta_{\rm diss})}
{P_a^{\rm std}(f_k;\hat{\bm\theta}_{\rm std})},
\end{aligned}
\label{eq:relative-snr-psd}
\end{equation}
where each PSD includes contributions from the PT signal, instrumental noise,
the DWD foreground, and the astrophysical power-law background.
For the mean periodograms, the injected dissipative parameters maximize the
dissipative likelihood because they reproduce the injected PSD, while
$\hat{\bm\theta}_{\rm std}$ maximizes the standard-PT likelihood. The likelihood
ratio evaluated on the mean data therefore compares the maximized likelihoods
under the two hypotheses, giving $\rho_{\rm rel,prof}^{2}=q_{\rm silk}^{\rm ideal}$.

\paragraph{Distinguishability in ideal data.}
Figure~\ref{fig:dissipative-envelope} shows where an injected dissipative PT
signal can be distinguished from standard PT. Each cell fixes the injected
$(\Ompeak,\fpeak)$, and its color shows the maximum relative SNR obtained
by varying $\fsilk$.
A cell is hatched when at least one scanned value of $\fsilk$ gives
$q_{\rm silk}^{\rm ideal}>q_{{\rm silk},0.95}(\bm\theta_{\rm std})$, indicating
that dissipation is distinguishable at the adopted threshold in ideal data.
The brackets give the $\fsilk$ intervals for which
$q_{\rm silk}^{\rm ideal}>q_{{\rm silk},0.95}(\bm\theta_{\rm std})$.

Near $\Ompeak\sim10^{-11}$, the accessible region
is concentrated around a few mHz; at $\Ompeak\sim10^{-10}$ it extends over
a broader range of peak frequencies. In the hatched cells, crossing the
ideal-data threshold requires a minimum relative SNR of about $1.7$--$2.3$,
depending on the cell-specific null threshold.
Weaker injections remain below the threshold throughout the scanned
range of $\fsilk$.

\paragraph{Detection probability of dissipation.}
For the eight grid cells distinguishable in ideal data in
Fig.~\ref{fig:dissipative-envelope}, we examine how the detection probability
varies with $\fsilk$. Figure~\ref{fig:dissipation-power} shows the results
from fluctuating mock data. At large $\fsilk$, the dissipative spectrum
approaches the standard PT form, making the two difficult to distinguish
and giving a low detection probability. At very small $\fsilk$, dissipation
strongly reduces the amplitude of the PT spectrum in Taiji's sensitive band,
lowering the detection probability.
Higher detection probabilities occur at intermediate values of $\fsilk$,
$\fsilk\sim\fpeak$, where the spectral modification is substantial while
the PT signal remains sufficiently strong.

However, Fig.~\ref{fig:dissipation-power} also shows pronounced dips in the
detection probability at intermediate values of $\fsilk$. For example, at
$\Ompeak=1.04\times10^{-10}$ and $\fpeak=5.97\,\mathrm{mHz}$, the detection
probability drops from $76.5\%$ at $\fsilk=1.57\,\mathrm{mHz}$ to $21\%$ at
$1.99\,\mathrm{mHz}$, before rising to $99.5\%$ at $2.37\,\mathrm{mHz}$.
The same behavior is also reflected in Fig.~\ref{fig:dissipative-envelope},
where several cells have two separate $\fsilk$ intervals.

Figure~\ref{fig:silk-dip-spectra} illustrates the spectral origin of this
behavior. Inside the dip, at $\fsilk=1.96\,\mathrm{mHz}$, dissipation shifts
the peak of the PT spectrum from $\fpeak=5.97\,\mathrm{mHz}$ to
$3.35\,\mathrm{mHz}$ and reduces its amplitude. The best-fitting standard PT
spectrum peaks at $3.36\,\mathrm{mHz}$, with a peak amplitude within $2\%$ of
the injected dissipative spectrum. The two spectra also remain close over a
broad frequency range around the peak. Outside the dip, at
$\fsilk=2.40\,\mathrm{mHz}$, differences remain on both sides of the peak,
even after adjusting the amplitude and peak frequency of the standard PT
spectrum. The corresponding $q_{\rm silk}^{\rm ideal}$ increases from $1.65$
inside the dip to $31.31$ outside~it.

Finally, we note an interesting competition between the two detection goals.
As discussed in
Sec.~\ref{sec:presence-dissipation-scale}, for peaks near
$1\,\mathrm{mHz}$ and $\fsilk\sim\fpeak$, dissipative PT is particularly
difficult to separate from instrumental noise and astrophysical components because of its
similarity to DWD. Yet the same modification
can make it easier to distinguish from standard PT, as seen in
Fig.~\ref{fig:dissipation-power}. Dissipation therefore brings a cost in
the signal strength needed to establish a PT-family component, but a gain
in sensitivity to departures from the standard spectrum once that component
is measurable.

\section{Conclusions}
\label{sec:discussion}

We have examined whether Taiji can detect a PT background and
distinguish a dissipative PT spectrum from standard PT. Our Bayesian analysis
reveals strong parameter degeneracies and multimodal posterior distributions.
In particular, we find that the choice of prior on $\fpeak$ can significantly
affect the inferred strength of dissipation. In strongly degenerate regions,
nested sampling struggled to explore the complex posterior geometry, yielding
posterior and evidence estimates that varied substantially between independent
runs. We therefore used frequentist profile-likelihood tests calibrated with
mock data to assess the detectability of PT signals and their dissipative
features.

The location of the PT peak, $\fpeak$, strongly affects detectability.
When $\fpeak$ lies near the DWD turnover, spectral confusion between the two
components raises the SNR required to identify a PT contribution. At higher
frequencies, the astrophysical power law can also contribute to this confusion,
although its effect is less pronounced. Dissipation can further enhance the
degeneracy with the DWD foreground by shifting the PT peak closer to the DWD
turnover and steepening the high-frequency tail. At $\fpeak=1.13\,\mathrm{mHz}$,
lowering $\fsilk$ from the weak-dissipation limit to $1.73\,\mathrm{mHz}$
raises the required SNR in ideal data from about 27 to 147. As $\fsilk$
decreases further, the PT peak moves below the DWD turnover and the required
SNR decreases again.

Distinguishing dissipative PT from standard PT requires both a sufficiently
strong signal and an appreciable modification of its spectral shape. Large
$\fsilk$ produces little departure from standard PT, while very small
$\fsilk$ suppresses too much signal power. The two spectra are therefore
generally easier to distinguish when $\fsilk\sim\fpeak$. However, at certain
intermediate values of $\fsilk$, a standard PT spectrum with a lower amplitude
and a shifted peak can closely reproduce the dissipative spectrum across
Taiji's sensitive band, leading to pronounced dips in the detection probability.

These results reveal a competition between detecting the PT component and
resolving its dissipative structure. When $\fpeak$ lies near the DWD turnover, dissipation can
make the signal harder to separate from instrumental noise and astrophysical components while
making it easier to distinguish from standard PT, provided that the PT signal
remains sufficiently strong. Accounting for dissipation is therefore important
for identifying a PT background. A measurement of the dissipation scale could
also provide insight into the transport properties of the primordial plasma
and the lifetime of the sound waves, offering a way to probe the underlying
new physics.

We note that our analysis assumes a stationary, equal-arm Taiji constellation
and models both the instrumental noise and the GWB components as stationary and
Gaussian, with the latter also taken to be isotropic. In reality, the arm lengths
vary with time, and the Galactic DWD foreground is anisotropic. Together with the
orbital motion of the constellation, this anisotropy produces an annual
modulation of the observed foreground~\cite{Adams:2013qma,Boileau:2021sni}.
Including these effects would provide a more complete assessment of the detection
prospects and may help separate the PT signal from the astrophysical components.
Meanwhile, a future network of space-based gravitational-wave detectors offers
promising prospects for detecting and characterizing PT backgrounds. The
cross-correlations between Taiji, LISA, and TianQin could enhance sensitivity to
the PT signal and help distinguish the spectral features induced by
dissipation~\cite{Liang:2024tgn,Cheng:2025kku,Sun:2026dsp}.

\begin{acknowledgments}
This work was supported by the National Natural Science Foundation of
China (NSFC) under Grant Nos. 12475109 and 12547104.
H.Z. is deeply grateful to his family and friends for their selfless love
and support. This work would not have been possible without them.
\end{acknowledgments}

\appendix
\section{Relation to Bayesian model comparison}
\label{app:bayesian-comparison}

The sampling difficulties discussed in the main text prevented us from
obtaining sufficiently repeatable evidence estimates for Bayesian model
comparison. We therefore use profile-likelihood statistics for detection.
Their connection to Bayes factors can be seen by considering the same data
and taking each model's prior and search ranges to be the same.

The evidence for model $M$ can then be written as
\begin{equation}
\begin{aligned}
Z_M&=e^{\hat\ell_M}V_M,
\\
V_M&=\int
\pi(\bm\theta\mid M)
\exp\!\left[
\ln\mathcal L_M(d\mid\bm\theta)-\hat\ell_M
\right]
\,\dd\bm\theta .
\end{aligned}
\label{eq:evidence-fit-volume-app}
\end{equation}
The factor $V_M$ measures how widely good fits extend under the prior,
relative to the maximum likelihood. The Bayes factor between two models
therefore satisfies
\begin{equation}
\ln B_{A,B}
=
\hat\ell_A-\hat\ell_B
+\ln\frac{V_A}{V_B}.
\label{eq:bayes-factor-fit-app}
\end{equation}

Bayesian model comparison thus depends both on how well a model can fit the
data and on how much of its prior yields good fits. Our test statistics $q$
correspond to what is known in statistics as a reduction in deviance. When the
alternative hypothesis provides a better fit, $q/2$ gives the first term in
Eq.~\eqref{eq:bayes-factor-fit-app}, $\hat\ell_A-\hat\ell_B$.
The additional term in the Bayes factor accounts for the prior weight of good
fits, so that $\ln B_{A,B}\simeq q/2$ when this term is small compared with the
likelihood gain.

The profile-likelihood approach therefore uses the same improvement in fit
that contributes to Bayesian model comparison, without requiring an
integration over the full parameter space. We assess the statistical
significance of this improvement using null distributions calibrated with
mock data.

\section{Algorithm for computing the maximum log likelihood}
\label{app:conventions}

Compensation between a PT signal and the noise and astrophysical components
can produce several competing likelihood maxima. A search started in one
region may converge without finding a better fit elsewhere. We therefore
search the competing regions separately and compare their best solutions.

To identify promising starting points, we use first-order derivatives to
estimate how the total PSD changes with the instrumental-noise and
astrophysical parameters. We project out these spectral variations from both
the data residual and the PT templates, allowing us to identify PT spectral
features that cannot be readily mimicked by adjusting these parameters. We
scan the PT spectral shapes, fitting a nonnegative amplitude for each
template, and refine the most promising candidates by maximizing the full
likelihood over all model parameters using gradient-based optimization.

We check for missed maxima using independent searches with different
starting points and shifted frequency grids. For a given model and dataset,
we consider two searches consistent when their maximum log likelihoods agree
within $0.05$. If the difference is larger, we perform additional searches
through the competing regions and retain the solution with the highest
likelihood.

\section{Viscous dissipation in the gravitational-wave spectrum from sound waves}
\label{app:viscous-damping}

We follow the sound shell model \cite{Hindmarsh:2016lnk,Hindmarsh:2019phv} and start from the gravitational-wave power spectrum sourced by the acoustic fluid,
\begin{align}
P_{\dot h}(k,t)
={}&
(16\pi G)^2\frac{1}{2}
\int_{t_d}^{t}\dd t_1
\int_{t_d}^{t}\dd t_2
\nonumber\\
&\times
\cos[k(t_1-t_2)]\,
U_\Pi(k,t_1,t_2).
\label{eq:Phdot-app}
\end{align}
where $k$ is the gravitational-wave wavenumber and $U_\Pi$ is the unequal-time correlator of the transverse-traceless fluid source~\cite{Hindmarsh:2019phv}. In the sound shell model, the latter is written as
\begin{align}
U_\Pi(k,t_1,t_2)
={}&
4\bar w^2\frac{1}{4\pi^2k}
\int_0^\infty \dd q
\int_{|q-k|}^{q+k}\dd\tilde q
\nonumber\\
&\times
\frac{q^3}{\tilde q}(1-\mu^2)^2
P_v(q)P_v(\tilde q)
\nonumber\\
&\times
\cos[\omega(t_1-t_2)]
\cos[\tilde\omega(t_1-t_2)] .
\label{eq:Upi-app}
\end{align}
Here $\bar w$ is the mean enthalpy density, $P_v$ is the spectrum of the fluid-velocity two-point correlation function, $\tilde q=|\mathbf q-\mathbf k|$, $\omega=c_s q$, $\tilde\omega=c_s\tilde q$, and
$\mu=(q^2+k^2-\tilde q^2)/(2kq)$.

It is useful to separate the time integral from the momentum-dependent part of Eq.~\eqref{eq:Upi-app}. Measuring time from the onset of the sound-wave source, $s_i=t_i-t_d$ and $T=t-t_d$, we define
\begin{align}
\Delta_0(T;k,q,\tilde q)
={}&
\frac12
\int_0^T\dd s_1
\int_0^T\dd s_2\,
\cos[k(s_1-s_2)]
\nonumber\\
&\times
\cos[\omega(s_1-s_2)]
\cos[\tilde\omega(s_1-s_2)] .
\label{eq:Delta0-app}
\end{align}
Using trigonometric identities, we express the time dependence in terms of
four frequency combinations:
\begin{align}
\Omega_1&=k+\omega+\tilde\omega, &
\Omega_2&=k+\omega-\tilde\omega,
\nonumber\\
\Omega_3&=k-\omega+\tilde\omega, &
\Omega_4&=k-\omega-\tilde\omega .
\label{eq:Omega-combinations}
\end{align}
The time integral then reduces to
\begin{equation}
\Delta_0(T;k,q,\tilde q)
=
\frac18\sum_{a=1}^{4}
\mathcal K_0(\Omega_a,T),
\label{eq:Delta0-sum}
\end{equation}
where
\begin{equation}
\mathcal K_0(\Omega,T)
=
\left|\int_0^T\dd s\,e^{\ii\Omega s}\right|^2
=
\frac{2[1-\cos(\Omega T)]}{\Omega^2}.
\label{eq:K0-app}
\end{equation}

Among the four frequency combinations in Eq.~\eqref{eq:Omega-combinations}, only
$\Omega_4$ can vanish in the physical momentum domain. Indeed,
$|q-\tilde q|\leq k\leq q+\tilde q$ together with $0<c_s<1$
excludes the difference-frequency condition, leaving
\begin{equation}
k=\omega+\tilde\omega=c_s(q+\tilde q)
\label{eq:resonance-app}
\end{equation}
as the only allowed resonance. In the following we therefore use
$\Omega\equiv k-\omega-\tilde\omega$ to measure the distance from the resonant configuration.

We now include viscous attenuation by multiplying each sound mode by
$\exp[-\Gamma(q)(t-t_d)]$. In the long-wavelength regime relevant here, the attenuation rate scales as $\Gamma(q)\propto q^2$~\cite{Weinberg:1971mx,Guo:2023koq}. For a pair of modes it is convenient to introduce $\gamma(q,\tilde q)\equiv\Gamma(q)+\Gamma(\tilde q)$. The time integral in Eq.~\eqref{eq:Delta0-app} then becomes
\begin{align}
\Delta_\gamma(T;k,q,\tilde q)
={}&
\frac12
\int_0^T\dd s_1
\int_0^T\dd s_2\,
e^{-\gamma(s_1+s_2)}
\nonumber\\
&\times
\cos[k(s_1-s_2)]
\cos[\omega(s_1-s_2)]
\nonumber\\
&\times
\cos[\tilde\omega(s_1-s_2)] .
\label{eq:Deltagamma-app}
\end{align}
The corresponding kernel for each frequency combination can be evaluated directly:
\begin{align}
\mathcal K_\gamma(\Omega,T)
&=
\left|
\int_0^T\dd s\,e^{-(\gamma-\ii\Omega)s}
\right|^2
\nonumber\\
&=
\frac{
1+e^{-2\gamma T}
-2e^{-\gamma T}\cos(\Omega T)
}{
\gamma^2+\Omega^2
}.
\label{eq:Kgamma-app}
\end{align}
Hence $\Delta_\gamma=\frac18\sum_a\mathcal K_\gamma(\Omega_a,T)$, in direct analogy with Eq.~\eqref{eq:Delta0-sum}.

To connect this result with the momentum integral, consider the neighborhood of the resonance at fixed $k$ and $q$. Since
$\Omega=k-c_s(q+\tilde q)$, one has
$\dd\tilde q=-\dd\Omega/c_s$ and the resonant value is
$\tilde q_{\rm res}=k/c_s-q$. If the remaining momentum-dependent factors vary slowly across the resonance peak, the integration over $\tilde q$ may be written locally as
\begin{align}
&\int \dd\tilde q\,
W(k,q,\tilde q)\,
\mathcal K_\gamma(\Omega,T)
\nonumber\\
&\hspace{0.7cm}\simeq
\frac{W(k,q,\tilde q_{\rm res})}{c_s}
\int \dd\Omega\,
\mathcal K_\gamma(\Omega,T),
\label{eq:local-resonance-integral}
\end{align}
where $W$ denotes the remaining factors in the sound-shell integrand. The effect of dissipation is therefore controlled by the integrated weight of the resonance peak. Extending the $\Omega$ integral across the narrow peak gives
\begin{align}
\int_{-\infty}^{+\infty}\dd\Omega\,
\mathcal K_\gamma(\Omega,T)
&=
2\pi\int_0^T\dd s\,e^{-2\gamma s}
\nonumber\\
&=
\frac{\pi}{\gamma}
\left(1-e^{-2\gamma T}\right),
\label{eq:Kgamma-area}
\end{align}
whereas the non-dissipative result is
$\int \dd\Omega\,\mathcal K_0=2\pi T$. Thus a resonant pair is suppressed by
\begin{equation}
\phi(2\gamma T)
\equiv
\frac{1-e^{-2\gamma T}}{2\gamma T}.
\label{eq:phi-app}
\end{equation}
This factor can equivalently be viewed as the ratio of the effective source duration with dissipation,
$\int_0^T\dd s\,e^{-2\gamma s}$, to the non-dissipative duration $T$.

It remains to average this suppression over all mode pairs that satisfy Eq.~\eqref{eq:resonance-app}. We write $K=k/c_s$, $q=Kx$, and $\tilde q=K(1-x)$. Since $\Gamma(q)\propto q^2$, the combination entering Eq.~\eqref{eq:phi-app} can be written as
\begin{equation}
2\gamma T=\chi(k,T)g(x),
\qquad
g(x)=x^2+(1-x)^2,
\label{eq:alpha-gx}
\end{equation}
where $\chi(k,T)\propto Tk^2$ contains the overall dissipation strength and the source duration. The allowed range is $x_-=(1-c_s)/2\leq x\leq x_+=(1+c_s)/2$. Collecting the remaining factors of the resonant sound-shell spectrum into a positive weight function $F(k,x)$, the dissipative and non-dissipative contributions are proportional to
\begin{align}
\mathcal P_{\rm gw}^{\rm diss}(k,T)
&\propto
\int_{x_-}^{x_+}\dd x\,
F(k,x)\,
\phi[\chi(k,T)g(x)],
\nonumber\\
\mathcal P_{\rm gw}(k,T)
&\propto
\int_{x_-}^{x_+}\dd x\,
F(k,x).
\label{eq:damped-undamped-pair}
\end{align}
Their ratio therefore defines the net dissipation factor,
\begin{equation}
\begin{aligned}
\mathcal D(k,T)
&\equiv
\frac{\mathcal P_{\rm gw}^{\rm diss}(k,T)}
{\mathcal P_{\rm gw}(k,T)}
\\
&=
\frac{
\displaystyle
\int_{x_-}^{x_+}\dd x\,F(k,x)\,
\phi[\chi g(x)]
}{
\displaystyle
\int_{x_-}^{x_+}\dd x\,F(k,x)
}.
\end{aligned}
\label{eq:D-weighted}
\end{equation}
In other words, $\mathcal D$ is simply the sound-shell average of the suppression factor in Eq.~\eqref{eq:phi-app}.

Since $g(x)$ lies in the finite interval
$1/2\leq g(x)\leq(1+c_s^2)/2$, and $\phi(u)$ is continuous and monotonic for $u>0$, the weighted average in Eq.~\eqref{eq:D-weighted} can be represented by an effective value $g_{\rm eff}$ within the same interval,
\begin{equation}
\mathcal D(k,T)
=
\phi[\chi(k,T)g_{\rm eff}(k,T)].
\label{eq:geff-def}
\end{equation}
In general, $g_{\rm eff}$ can depend on $k$ and $T$. For a compact one-scale description, we approximate $g_{\rm eff}(k,T)$ by a constant $\bar g$ and absorb it into the dissipation scale defined by
\begin{equation}
\chi(k,T)\bar g
\equiv
\frac{k^2}{k_{\rm silk}^2(T)}.
\label{eq:ksilk-app}
\end{equation}
The spectrum then reduces to
\begin{equation}
\mathcal P_{\rm gw}^{\rm diss}(k,T)
\simeq
\mathcal P_{\rm gw}(k,T)
\frac{
1-e^{-k^2/k_{\rm silk}^2(T)}
}{
k^2/k_{\rm silk}^2(T)
}.
\label{eq:final-k-app}
\end{equation}
The dissipation factor approaches unity for $k\ll k_{\rm silk}$ and scales as $k^{-2}$ for $k\gg k_{\rm silk}$. Since the observed frequency is proportional to $k$, the same one-scale form may finally be written as
\begin{equation}
\mathcal P_{\rm gw}^{\rm diss}(f,T)
\simeq
\mathcal P_{\rm gw}(f,T)
\frac{
1-e^{-f^2/f_{\rm silk}^2(T)}
}{
f^2/f_{\rm silk}^2(T)
}.
\label{eq:final-f-app}
\end{equation}
At the end of the sound-wave stage, this one-scale suppression factor has the same functional form as the phenomenological factor in Sec.~\ref{sec:damping}.

\bibliography{references}

\end{document}